\RequirePackage{fix-cm}
\let\kernelLabel\label
\documentclass[aps,prl,twocolumn,10pt,superscriptaddress,floatfix]{revtex4-2}
\let\label\kernelLabel
\usepackage[T1]{fontenc}
\usepackage[stretch=35]{microtype}
\usepackage{amsmath}
\usepackage[scale=0.92]{tgheros}
\usepackage{graphicx}
\makeatletter
\let\switch@array\relax
\let\auto@bib@innerbib\@empty
\makeatother
\usepackage{tabularx}
\usepackage{booktabs}
\usepackage{longtable}
\usepackage[hidelinks,pdfusetitle]{hyperref}

\begin{document}

\title{Resolving and Reversing the Shower Curtain Effect}

\author{Sigbj\o rn L\o land Bore}
\email[Corresponding author: ]{s.l.bore@kjemi.uio.no}
\affiliation{Hylleraas Centre for Quantum Molecular Sciences, Department of Chemistry, University of Oslo, PO Box 1033 Blindern, 0315 Oslo, Norway}

\date{December 30, 2026}

\begin{abstract}
Why the shower curtain draws inward, even in cold showers, is an unresolved scientific question.
Combining a 2D model, 3D flow simulations, and experiments, we show that the shower curtain effect results from a spray-driven vortex and thermal buoyancy on roughly equal footing, with evaporation effects nearly canceling.
In cold, low-flow showers, buoyancy works in the opposite direction and can overcome the vortex, pushing the curtain outward (reverse shower curtain effect).
Because free-hanging curtains respond to torque, opposing pressures at different heights can reverse it even for net inward suction.
\end{abstract}

\maketitle

The shower curtain effect (SCE) is the physical phenomenon of shower curtains billowing inward while the shower is running, ultimately clinging to the bather's legs, wreaking havoc in an everyday morning ritual.
The simple act of turning on the shower sets in motion a complex set of physical processes: gushing water creating airflow, a temperature gradient from the warm shower water to the colder bathroom, droplet impact, and water evaporation.
As a result, the debate over the ultimate cause of SCE persists.

Despite the controversy, the scientific literature on SCE is sparse, with qualitative discussions~\cite{Bartlett1996,Eastwell2007} and, to our knowledge, no peer-reviewed quantitative studies addressing it.
There are two main camps as to the cause.
The buoyancy camp emphasizes hot humid shower air rising into the colder bathroom, creating suction.
This camp is often dismissed by pointing out SCE being present even for cold showers.
The flow camp often refers to the Bernoulli principle, that along flow lines of fast-moving air from the showerhead, pressure is lowered, creating suction.
The flow camp was strengthened by the research of Schmidt, who performed a computational fluid dynamics (CFD) simulation of a bathtub shower, showing the formation of a horizontal vortex that creates suction, which earned him the Ig Nobel Prize~\cite{Schmidt2001}. While pioneering, his single simulation did not consider key effects of heat transfer, evaporation, a bather, and a flexible curtain, leaving the relative role of buoyancy and other effects quantitatively unresolved.
In a detailed blog post, Vaseghi~\cite{Vaseghi2026} combined 3D CFD with a curtain model, finding comparable contributions from spray-driven flow and thermal buoyancy to SCE in a hot shower.

In this Letter we quantitatively resolve SCE by combining an analytical 2D model, shower stall experiments, and 3D computational fluid dynamics with fluid-structure interaction (3D CFD--FSI) simulations.
In both a real shower stall and 3D simulations, the combination of vortex suction and thermal buoyancy explains both SCE in hot showers and previously unreported outward deflection in cold, low-flow showers (reverse SCE).
These results can be predicted by a universal phase diagram separating ordinary SCE, bather contact, and reverse SCE.

\begin{figure*}[t]
\centering
\includegraphics{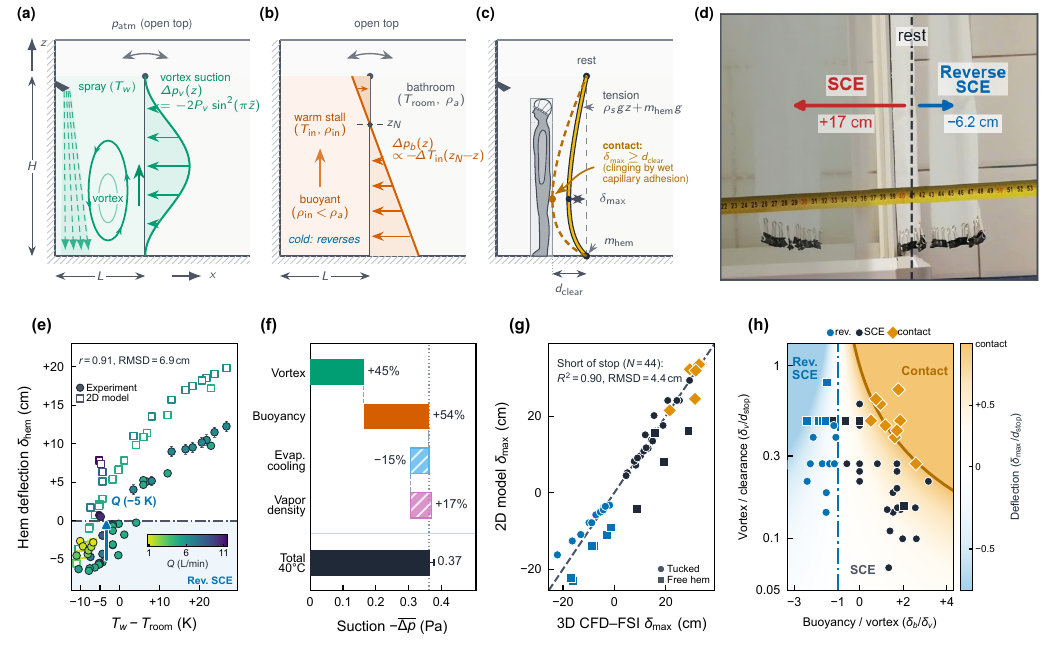}
\caption{\textbf{2D model, experiments, and 3D CFD--FSI simulations for SCE.}
\textbf{(a)}~Spray-driven vortex and resulting pressure profile.
\textbf{(b)}~Thermal buoyancy with neutral pressure plane $z_N$ due to venting.
\textbf{(c)}~Gravity-tensioned curtain deflection and bather contact.
\textbf{(d)}~Superimposed shower curtain photos at rest (dashed), under hot SCE ($T_w - T_{\mathrm{room}} = +20\,\mathrm{K}$), and under cold reverse SCE ($-9\,\mathrm{K}$); deflections are parallax-corrected.
\textbf{(e)}~Experimental hem deflection $\delta_{\mathrm{hem}}$ (circles) and 2D model predictions (open squares) versus $T_w - T_{\mathrm{room}}$, colored by flow rate $Q$. Error bars are mostly smaller than the circles.
\textbf{(f)}~Suction budget from discrete-droplet rigid-wall 3D CFD at standard shower conditions.
\textbf{(g)}~Deflection parity between the 2D model and 3D CFD--FSI.
\textbf{(h)}~Universal phase diagram from the 2D model (background) and $N=53$ 3D CFD--FSI runs (markers).}
\label{fig:prl_hero}
\end{figure*}

Our 2D model for SCE predicts curtain deflection from shower conditions, stall geometry, and curtain weight by combining steady-state balances of force, mass, and heat with standard engineering approximations, using no fitted parameters.
The downward spray in \hyperref[fig:prl_hero]{Fig.~\ref*{fig:prl_hero}(a)} drags air along~\cite{Ghosh1994} and drives a horizontal vortex with its axis parallel to the curtain.
From the steady inviscid Euler equation (Supplemental Material \hyperref[sec:si_vortex]{Sec.~\ref*{sec:si_vortex}}~\cite{SM}), the vortex pressure difference across a curtain of height $H$ at height $z$ above the hem ($\Delta p = p_{\mathrm{in}} - p_{\mathrm{out}}$, negative inward) is
\begin{equation}
\Delta p_v(z) = -2 P_v \sin^2\!\left(\pi\tilde{z}\right),
\qquad
P_v = \frac{\rho_w Q g H_s}{K_{\mathrm{loop}}\,v_t\,L W},
\label{eq:prl_vortex}
\end{equation}
where $\tilde{z}$ is the height above the hem in units of $H$. The mean vortex suction $P_v = \overline{|\Delta p_v|}$ is the weight of water in flight (water density $\rho_w$, flow rate $Q$, gravity $g$, fall height $H_s$, droplet terminal speed $v_t$) per stall floor area $LW$ (depth $\times$ width), divided by the loop-loss coefficient $K_{\mathrm{loop}}$ that quantifies loss in dynamic pressure per vortex loop.

The pressure difference due to thermal buoyancy changes sign at the neutral pressure plane $z_N$ (\hyperref[fig:prl_hero]{Fig.~\ref*{fig:prl_hero}(b)}).
Venting through curtain gaps at side and bottom sets $z_N$ below the curtain rod, while the balance between falling droplets and air exchange fixes the stall air temperature difference $\Delta T_{\mathrm{in}} = T_{\mathrm{in}} - T_{\mathrm{room}}$:
\begin{equation}
\begin{aligned}
\Delta p_b(z) &= -\rho_a g\,\frac{\Delta T_{\mathrm{in}}}{T_{\mathrm{room}}}\,(z_N - z), \\
\Delta T_{\mathrm{in}} &= \frac{\mathrm{NTU}}{1 + \mathrm{NTU}}\,(T_w - T_{\mathrm{room}}),
\end{aligned}
\label{eq:prl_buoy}
\end{equation}
where $\rho_a$ is air density, and $T_{\mathrm{room}}$ and $T_w$ are bathroom and water temperatures.
The number of transfer units ($\mathrm{NTU}$) measures how well droplets transfer heat to the air relative to the heat transfer by air exchange, and is estimated from droplet surface area and air-exchange rate (Supplemental Material \hyperref[sec:si_buoyancy]{Sec.~\ref*{sec:si_buoyancy}}~\cite{SM}).
Averaging Eq.~\eqref{eq:prl_buoy} over $H$ gives mean buoyancy suction $P_b = \tfrac{1}{2}\eta_b \rho_a g H \Delta T_{\mathrm{in}}/T_{\mathrm{room}}$, where the vented buoyancy factor $\eta_b = 2z_N/H - 1$ is the fraction of sealed-gap buoyancy that survives venting.

Combining Eqs.~\eqref{eq:prl_vortex} and \eqref{eq:prl_buoy} (neglecting evaporation as justified below) yields the curtain pressure difference $\Delta p(z) = \Delta p_v(z) + \Delta p_b(z)$ and net suction $-\overline{\Delta p} = P_v(1 + \mathrm{Ri}_s)$, where $\mathrm{Ri}_s = P_b/P_v$ is the shower Richardson number.
Assuming small displacements, the deflection $\delta(\tilde{z})$ (positive inward) of the gravity-tensioned curtain is linear in $\Delta p$ (\hyperref[fig:prl_hero]{Fig.~\ref*{fig:prl_hero}(c)}, Supplemental Material \hyperref[sec:si_quadrature]{Sec.~\ref*{sec:si_quadrature}}~\cite{SM}).
The deflection thus decomposes into vortex and buoyancy shapes $\phi_v$ and $\phi_b$:
\begin{equation}
\delta(\tilde{z}) = \frac{P_v H}{\rho_s g(1 + \mu)}\Bigl[\phi_v(\tilde{z};\mu) + \mathrm{Ri}_s\,\phi_b(\tilde{z};\mu,\eta_b)\Bigr],
\label{eq:prl_dmax}
\end{equation}
where $\rho_s$ is the mass per area of the curtain, $m_{\mathrm{hem}}$ is the mass per length of the bottom hem, and $\mu = m_{\mathrm{hem}}/(\rho_s H)$.
The vortex and buoyancy terms thus scale as $\delta_v \propto P_v \propto Q$ and $\delta_b \propto P_b \propto \tfrac{\mathrm{NTU}}{1 + \mathrm{NTU}}\,(T_w - T_{\mathrm{room}})$, where the $\mathrm{NTU}$ factor grows sublinearly with $Q$.
Three effective parameters ($K_{\mathrm{loop}}$, $\eta_b$, and the orifice discharge coefficient $C_d$ entering $\mathrm{NTU}$) follow from stall geometry and standard approximations (Supplemental Material \hyperref[sec:si_params]{Sec.~\ref*{sec:si_params}}~\cite{SM}); none are fitted.
Notably, the 2D model predicts that a reverse SCE can occur under cold, low-flow showers in warm bathrooms ($\mathrm{Ri}_s < 0$) when reversed buoyancy overcomes vortex suction.

To experimentally test this vortex--buoyancy competition and the existence of the predicted reverse SCE, we tracked a weighted free-hem curtain strip cut from polyethylene vinyl acetate (PEVA) hanging in the doorway of a glass shower stall.
By varying water temperature and flow rate (\hyperref[app:exp]{Appendix~\ref*{app:exp}}), we control the effects of thermal buoyancy and the spray-driven vortex, respectively.
\hyperref[fig:prl_hero]{Figure~\ref*{fig:prl_hero}(d)} shows ordinary SCE for a hot shower and reverse SCE for a cold, low-flow shower in a warm bathroom.
In \hyperref[fig:prl_hero]{Fig.~\ref*{fig:prl_hero}(e)}, lowering $T_w - T_{\mathrm{room}}$ drives the curtain from ordinary to reverse SCE, while higher $Q$ near $T_w - T_{\mathrm{room}} \approx -5\,\mathrm{K}$ pushes the hem back toward its rest position as the spray-driven vortex strengthens.
We evaluated the 2D model using the measured glass shower stall geometry and doorway gaps (Supplemental Material \hyperref[sec:si_buoyancy]{Sec.~\ref*{sec:si_buoyancy}}~\cite{SM}).
Although predicted and measured deflections are strongly correlated (Pearson $r = 0.91$), the 2D model systematically overpredicts inward deflection, with a root-mean-square deviation (RMSD) of $6.9\,\mathrm{cm}$.
A mean inward bias of $6.1\,\mathrm{cm}$ accounts for $80\%$ of the mean squared error.
This bias is small for low flow rates but pronounced at moderate to high flow rates.

While experiments confirm the vortex--buoyancy competition and reverse SCE in a real stall, the single experimental setup cannot separate individual pressure contributions or test a full-width curtain.
To address both limitations, we performed 109 3D simulations with either a flexible curtain or a rigid wall (\hyperref[app:cfd]{Appendix~\ref*{app:cfd}}).
We define standard shower conditions as a $40^\circ\mathrm{C}$, $9\,\mathrm{L/min}$ shower in an open $25^\circ\mathrm{C}$ bathroom with a standing bather and a tucked PEVA curtain.
\hyperref[fig:prl_hero]{Figure~\ref*{fig:prl_hero}(f)} shows the contributions of individual mechanisms to net suction, obtained from discrete-droplet rigid-wall simulations.
The two main hypothesized mechanisms, vortex and buoyancy (from heating without evaporation), dominate and are of similar magnitude.
Thus neither mechanism tells the full story: in hot showers, they work together, while in cold showers they compete, even leading to reverse SCE.
Similar competition between droplets and thermal buoyancy governs sprinkler--smoke interactions~\cite{Cooper1995}.

Interestingly, evaporation nearly cancels out, despite being thermodynamically a strong effect that could drastically affect the conditions of the shower stall.
We did not include evaporation in the 2D model, but its net effect can be approximated by two terms:
\begin{subequations}
\begin{equation}
\frac{\Delta\rho_{\mathrm{evap}}}{\rho_a}
\approx -\frac{\Delta T_{\mathrm{evap}}}{T_{\mathrm{room}}} - \epsilon_v\,\Delta Y_v,
\end{equation}
where $\Delta\rho_{\mathrm{evap}}/\rho_a$ is the relative evaporative change in stall air density, $\Delta T_{\mathrm{evap}}$ is the evaporative shift in stall air temperature, $\Delta Y_v$ is the increase in water-vapor mass fraction, and $\epsilon_v = M_{\mathrm{dry}}/M_{\mathrm{H_2O}} - 1 \approx 0.608$.
The first term is evaporative cooling ($\Delta T_{\mathrm{evap}} < 0$) from the latent heat of the droplets, which makes the air denser.
The second term is the vapor-density effect from displacing heavier air molecules with lighter water-vapor molecules.
We find that (see Supplemental Material \hyperref[sec:si_evap]{Sec.~\ref*{sec:si_evap}}~\cite{SM}):
\begin{equation}
\frac{\Delta\rho_{\mathrm{evap}}}{\rho_a}
\approx \left(\alpha_a\frac{h_{\mathrm{fg}}}{\epsilon_v\,c_{p,a} T_{\mathrm{room}}} - 1\right)\epsilon_v\,\Delta Y_v,
\label{eq:prl_evap}
\end{equation}
\end{subequations}
where $h_{\mathrm{fg}}$ is the latent heat of vaporization, $c_{p,a}$ is the air specific heat, and $\alpha_a$ is the fraction of latent heat drawn from the air rather than the falling droplets.
Inserting physical values, we obtain $\alpha_a h_{\mathrm{fg}}/(\epsilon_v c_{p,a} T_{\mathrm{room}}) \approx 0.63\text{--}0.75$ in the single-size 2D model and $0.88\text{--}0.90$ in polydisperse rigid-wall 3D CFD (${\sim}90\%$ cancellation).

\begin{figure*}[!t]
\centering
\includegraphics[width=7.00in]{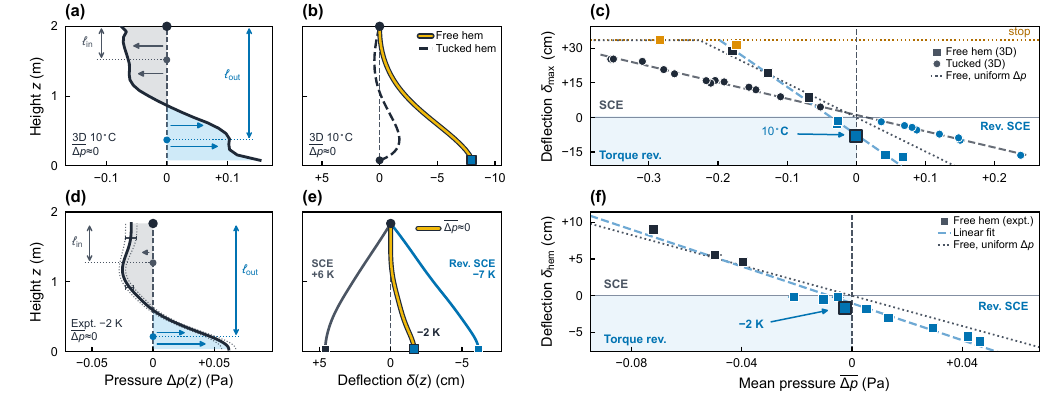}
\caption{\textbf{Torque-driven reversal.}
\textbf{(a,d)}~Curtain pressure profiles for 3D CFD--FSI and experiments for $T_w - T_{\mathrm{room}} = -15\,\mathrm{K}$ and $-2\,\mathrm{K}$, respectively, with lever arms marked, at near-zero net suction.
\textbf{(b,e)}~3D CFD--FSI curtain and experimental deflection $\delta(z)$.
\textbf{(c,f)}~3D CFD--FSI signed maximum deflection and experimental hem deflection versus mean curtain pressure difference $\overline{\Delta p}$.
}
\label{fig:prl_torque}
\end{figure*}

\hyperref[fig:prl_hero]{Figure~\ref*{fig:prl_hero}(g)} compares the 2D model with 3D CFD--FSI.
The 2D model reproduces the signed maximum deflection $\delta_{\max}$ for runs that stay short of the $3.5\,\mathrm{cm}$ minimum-gap stop (\hyperref[app:cfd]{Appendix~\ref*{app:cfd}}) to an RMSD of $4.4\,\mathrm{cm}$ ($R^2=0.90$).
The main outliers in \hyperref[fig:prl_hero]{Fig.~\ref*{fig:prl_hero}(g)} are free-hem runs.
Similar accuracy is achieved for the mean curtain pressure difference $\overline{\Delta p}$ across all $N=53$ benchmark runs to $\mathrm{RMSD} = 0.04\,\mathrm{Pa}$ ($R^2=0.96$).
As shown in \hyperref[app:verification]{Appendix~\ref*{app:verification}}, this overall accuracy of deflection predictions is robust to reasonable ranges of the three effective parameters, and 3D CFD--FSI predictions themselves are self-consistent over choices for mesh, numerical solvers, and droplet modeling.

Next, we use the 2D model to identify how shower conditions determine ordinary SCE, reverse SCE, and bather contact.
Let $\delta_v$ and $\delta_b$ be the signed maximum deflections of the vortex and buoyancy terms in Eq.~\eqref{eq:prl_dmax}, so $\delta_b/\delta_v = (\Phi_b/\Phi_v)\,\mathrm{Ri}_s$ with $\Phi_\alpha = \max\phi_\alpha$ (Supplemental Material \hyperref[sec:si_quadrature]{Sec.~\ref*{sec:si_quadrature}}~\cite{SM}).
For $\delta_b \ge 0$, $\delta_{\max} \simeq \delta_v + \delta_b$ (exact for a free hem, within $4\%$ tucked), so the 2D model predicts contact at bather clearance $d_{\mathrm{clear}}$ and reverse SCE when
\begin{subequations}\label{eq:prl_phases}
\begin{align}
\frac{\delta_v}{d_{\mathrm{clear}}}\!\left(1 + \frac{\delta_b}{\delta_v}\right) &\ge 1 \quad\text{(contact)}, \label{eq:prl_phase_cling} \\
\frac{\delta_b}{\delta_v} &< -1 \quad\text{(reverse SCE)}. 
\end{align}
\end{subequations}
To account for the minimum gap in the simulations, we replace $d_{\mathrm{clear}}$ in Eq.~\eqref{eq:prl_phase_cling} with $d_{\mathrm{stop}} = d_{\mathrm{clear}} - 3.5\,\mathrm{cm}$.
In \hyperref[fig:prl_hero]{Fig.~\ref*{fig:prl_hero}(h)}, all 53 flexible-curtain simulations in the benchmark collapse onto a single phase diagram in the dimensionless coordinates $(\delta_b/\delta_v,\allowbreak \delta_v/d_{\mathrm{stop}})$.
The 2D model correctly predicts the regime in 49 of the 53 simulations.
As the phase diagram shows, reverse SCE is strongest for cold, low-flow showers, whereas the spray-driven vortex pushes toward ordinary SCE, explaining why cold showers at higher flow rates or in cooler bathrooms still draw curtains inward.

To understand the transition between ordinary and reverse SCE, we compare vertical pressure profiles from 3D CFD--FSI and experiments at near-zero net suction (\hyperref[fig:prl_torque]{Figs.~\ref*{fig:prl_torque}(a,d)}, Supplemental Material \hyperref[sec:si_exp_pressure]{Sec.~\ref*{sec:si_exp_pressure}}~\cite{SM}).
The pressure profiles have similar shapes, with inward pressure on top and outward pressure at the bottom.
The outward pressure has the longer lever arm about the rod. The resulting torque reversal swings a free-hem curtain outward even at near-zero net suction, as shown in \hyperref[fig:prl_torque]{Figs.~\ref*{fig:prl_torque}(b,e)}.
Across many runs, we show deflection as a function of mean pressure $\overline{\Delta p}$ in \hyperref[fig:prl_torque]{Figs.~\ref*{fig:prl_torque}(c,f)}.
For a free hem, both 3D CFD--FSI and experiment show clear linear trends, with a region where reverse SCE occurs even under net inward suction.
Tucked 3D CFD--FSI runs similarly exhibit a linear dependence on mean pressure, but because tucking the bottom hem prevents torque reversal, SCE and reverse SCE separate at zero mean pressure.

\begin{figure*}[t]
\centering
\includegraphics[width=7.00in]{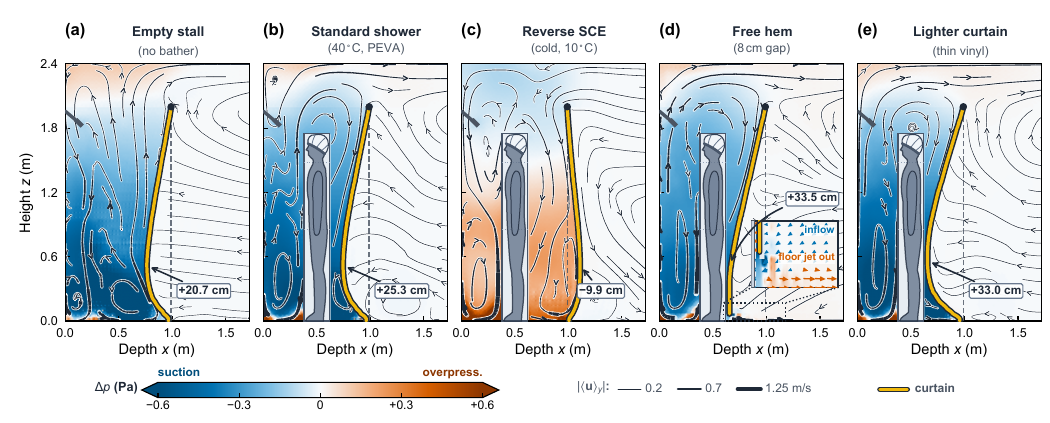}
\caption{\textbf{Space- and time-averaged 3D CFD--FSI pressure and velocity fields across different SCE regimes.}
\textbf{(a)}~Empty hot stall.
\textbf{(b)}~Standard shower conditions.
\textbf{(c)}~Cold reverse SCE.
\textbf{(d)}~Free-hem PEVA, with an inset magnifying the flow beneath the hem.
\textbf{(e)}~Light tucked curtain ($\rho_s=0.06\,\mathrm{kg/m^2}$).
The boxed labels report the time-averaged maximum deflections $\delta_{\max}$.
}
\label{fig:prl_cfd}
\end{figure*}

In \hyperref[fig:prl_cfd]{Fig.~\ref*{fig:prl_cfd}}, we report time-averaged pressure and velocity fields throughout the shower stall obtained from 3D CFD--FSI under five different shower conditions.
In the empty stall (\hyperref[fig:prl_cfd]{Fig.~\ref*{fig:prl_cfd}(a)}), the spray drives a complex circulation, with air speeds reaching ${\sim}1\,\mathrm{m/s}$ and strong suction near the bottom of the curtain.
Adding a bather (\hyperref[fig:prl_cfd]{Fig.~\ref*{fig:prl_cfd}(b)}) redirects most of the return flow up the back corners of the stall, yet the maximum inward deflection increases by $4.5\,\mathrm{cm}$.
Interestingly, there are two counter-rotating vortices in 3D CFD--FSI as opposed to the single vortex in the 2D model.
Nevertheless, both models predict similar net suction because the same total droplet force drives the circulation in both cases (Supplemental Material \hyperref[sec:si_vortices]{Sec.~\ref*{sec:si_vortices}}~\cite{SM}).
In the cold shower (\hyperref[fig:prl_cfd]{Fig.~\ref*{fig:prl_cfd}(c)}), the circulation is weaker and buoyancy overcomes vortex suction, pushing the curtain outward (reverse SCE).

For a free hem (\hyperref[fig:prl_cfd]{Fig.~\ref*{fig:prl_cfd}(d)}), there is a shear flow below the curtain, with an outward floor jet along the bottom and a small inflow just at the hem.
This venting below draws colder air into the shower, reducing buoyancy effects by cooling the stall, while the outward jet strengthens the vortex.
Overall, the stronger vortex does not offset the lost buoyancy, with net suction dropping by ${\sim}20\%$.
However, because the bottom hem is no longer tucked, the curtain swings further inward even under this weaker suction.

In \hyperref[fig:prl_cfd]{Fig.~\ref*{fig:prl_cfd}(e)}, using a lighter curtain we obtain a deflection almost touching the bather; full contact is prevented in 3D CFD--FSI by the $3.5\,\mathrm{cm}$ minimum-gap stop.
We find no evidence of a Coand\u{a} effect~\cite{Wille1965,Eastwell2007} or Venturi gap amplification of Bernoulli or vortex suction.
Net suction remains close to constant as the bather--curtain gap narrows from $37\,\mathrm{cm}$ down to $4.0\,\mathrm{cm}$ (Supplemental Material \hyperref[sec:si_coanda]{Sec.~\ref*{sec:si_coanda}}~\cite{SM}), since air can bypass the narrowing gap.
As such, flow arguments are not a credible explanation for clinging of the curtain to the leg.
A far more plausible explanation is wet capillary adhesion~\cite{deGennes2004} of order $10^{2}\,\mathrm{Pa}$ (Supplemental Material \hyperref[sec:si_coanda]{Sec.~\ref*{sec:si_coanda}}~\cite{SM}), which is over two orders of magnitude stronger than the typical $0.35\,\mathrm{Pa}$ net suction in shower stalls.

In conclusion, our 2D model, experiments, and 3D CFD--FSI simulations show that the spray-driven vortex and vented thermal buoyancy contribute roughly equally to SCE in hot showers, with evaporation effects nearly canceling.
In cold showers, however, the two mechanisms compete.
While vortex suction can still draw the curtain inward at high flow rates, buoyancy can prevail at low flow rates and push the curtain outward (reverse SCE).
For a free hem, torque reversal can even cause reverse SCE under net inward suction.

\begin{acknowledgments}
This work was supported by the Research Council of Norway through the Centre of Excellence Hylleraas Centre for Quantum Molecular Sciences under Grant No.~262695 and the Young Researcher Talent Grant No.~344993, and by the Centre for Advanced Study (CAS) at the Norwegian Academy of Science and Letters.
The simulations were performed on resources provided by Sigma2---the National Infrastructure for High-Performance Computing and Data Storage in Norway, under Grants No.~NN4654K and No.~NS4654K.
I acknowledge research access grants from Anthropic (AI for Science Program and Claude Team plan for scientists), Google (Antigravity for scientists), and OpenAI (ChatGPT for Academic Researchers).
I would like to acknowledge Gaute Linga for extensive review of the manuscript, in particular for his suggestions on details of the 2D model and 3D CFD--FSI, Hildegunn Vada at Sigma2 for encouraging this work, and Nora Vedaa Scheel for ironing out creases in the curtain strip and aiding in setting up the experiment.
\end{acknowledgments}

The author declares no competing interests.

\emph{AI use disclosure}---Claude Opus 5.5 and 5.6 and Claude Fable 5.2 (Anthropic), Gemini 4 Neon (Google), and GPT-6.2 and GPT-6.3 Astra in Codex (OpenAI) were used to assist with simulation workflows, analysis scripts, and manuscript writing.
The author directed the work, checked that the 2D model equations in the manuscript are correctly coded, inspected the 3D CFD--FSI inputs, checked by hand that the 3D curtain reconstructions of the shower experiments are consistent with a sample of the camera images, and takes full responsibility for the content.

\emph{Data availability}---The OpenFOAM case setups and custom solver code, simulation datasets, experimental tracking data, standalone interactive 3D experimental viewer (\texttt{curtain\_\allowbreak 3d\_\allowbreak stall\_\allowbreak viewer.html}), 2D model code, and analysis scripts that support the findings of this article are openly available on Zenodo~\cite{Bore2026}.

\section*{End Matter}
\makeatletter
\let\saved@hangfrom@section\@hangfrom@section
\let\saved@sectioncntformat\@sectioncntformat
\makeatother
\appendix
\setcounter{secnumdepth}{1}

\section{Experimental procedure}
\label{app:exp}
\begin{figure}[b]
\centering
\includegraphics{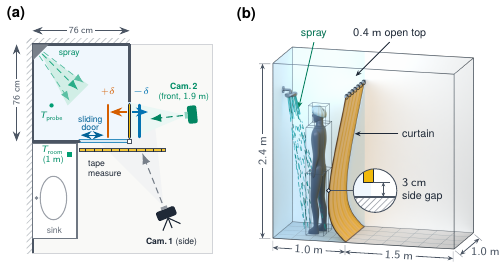}
\caption{\textbf{Experimental and 3D CFD--FSI setups.} \textbf{(a)}~Top-down plan of the corner glass shower stall with doorway curtain strip, cameras, and thermometers.
\textbf{(b)}~3D OpenFOAM shower stall and bathroom domain with a standing bather and shower spray.}
\label{fig:prl_setup}
\end{figure}

Experiments used a $76\times 76\,\mathrm{cm}^2$ corner glass shower stall (\hyperref[fig:prl_setup]{Fig.~\ref*{fig:prl_setup}(a)}; height $198\,\mathrm{cm}$, showerhead $192\,\mathrm{cm}$, $14\,\mathrm{cm}$ tray rim) in an unventilated bathroom.
The sliding glass half-door on the left was closed for all measurements reported here.
The two-camera setup in \hyperref[fig:prl_setup]{Fig.~\ref*{fig:prl_setup}(a)} was used (some measurements used a single camera; see Supplemental Material \hyperref[sec:si_exp]{Sec.~\ref*{sec:si_exp}}~\cite{SM}), with a gridded flat PEVA curtain strip ($26.3\,\mathrm{cm}$ wide, $\rho_s = 0.098\,\mathrm{kg/m^2}$) hung across the $31\,\mathrm{cm}$ doorway ($2.5\,\mathrm{cm}$ side and bottom gaps) weighted with 11 binder clips ($m_{\mathrm{hem}} = 0.055\,\mathrm{kg/m}$, $\mu \approx 0.31$).
Flow rates ($0.8\text{--}11.5\,\mathrm{L/min}$) were measured by bucket-and-stopwatch fills and water temperatures ($12.8\text{--}45.4^\circ\mathrm{C}$) using the same water.
\hyperref[fig:prl_hero]{Figure~\ref*{fig:prl_hero}(e)} shows all 45 measurement windows individually; repeats near $T_w \approx T_{\mathrm{room}}$ spread by more than the measurement error, likely because the stall walls equilibrate slowly.
Side tripod Cam.~1 viewed the lower strip and weighted hem partly through the glass door, overhead front Cam.~2 ($1.9\,\mathrm{m}$) viewed the full gridded strip, and thermometers logged counter $T_{\mathrm{room}}$ ($1\,\mathrm{m}$) and tray $T_{\mathrm{probe}}$.
\begin{figure*}[t]
\centering
\includegraphics[width=7.00in]{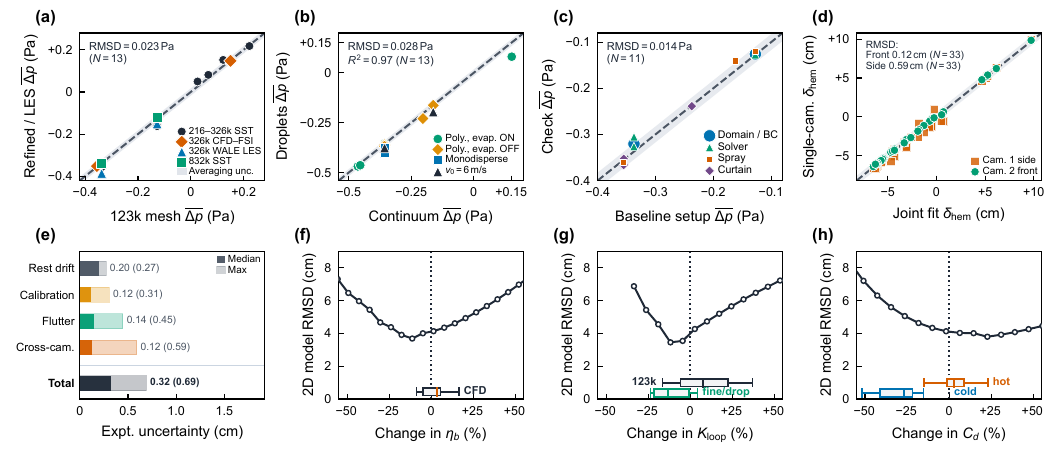}
\caption{\textbf{Sensitivity analysis for 3D CFD--FSI simulations, experiment, and 2D model.}
\textbf{(a--c)}~Parity plots for the time- and area-averaged curtain pressure difference $\overline{\Delta p}$.
The shaded band ($\pm0.02\,\mathrm{Pa}$) estimates the time-averaging uncertainty from the median absolute difference in mean $\Delta p$ between the two halves of each averaging window across all verification runs.
\textbf{(a)}~Baseline mesh versus refined meshes for rigid and flexible curtains in hot, isothermal, and cold showers, and versus coarse-grid large-eddy simulation (LES) with the wall-adapting local eddy-viscosity (WALE) model~\cite{Nicoud1999}.
\textbf{(b)}~Continuum spray versus discrete-droplet spray.
\textbf{(c)}~Baseline setup versus changes to the domain and boundary conditions (doubled bathroom length, closed isothermal bathroom), solver settings (isothermal solver, halved Courant limit, non-orthogonal correction), spray model (spray exclusion around the bather, droplet deceleration), and horizontal curtain tension.
\textbf{(d)}~Experimental hem-deflection parity for windows recorded by both cameras: joint fit versus front-only (Cam.~2) and independent side-only (Cam.~1) reconstructions (shaded band: $\pm0.59\,\mathrm{cm}$ side-only RMSD).
\textbf{(e)}~Hem-deflection uncertainty budget across $N=45$ windows (dark bars: median; light bars and parentheses: max), combined as independent errors into the total.
\textbf{(f--h)}~Sensitivity of the 2D model RMSD across all $N=53$ benchmark runs to each effective parameter, as a percentage change from its 2D model value in each geometry:
\textbf{(f)}~vented buoyancy factor $\eta_b$ (below Eq.~\eqref{eq:prl_buoy}),
\textbf{(g)}~loop-loss coefficient $K_{\mathrm{loop}}$ (Eq.~\eqref{eq:prl_vortex}), and
\textbf{(h)}~orifice discharge coefficient $C_d$ (Supplemental Material \hyperref[sec:si_buoyancy]{Sec.~\ref*{sec:si_buoyancy}}~\cite{SM}); dotted lines mark our 2D model values and lower boxplots show values inferred directly from rigid-wall 3D CFD.}
\label{fig:prl_robustness}
\end{figure*}

To obtain the deflections in \hyperref[fig:prl_hero]{Fig.~\ref*{fig:prl_hero}(e)} and vertical profiles in \hyperref[fig:prl_torque]{Figs.~\ref*{fig:prl_torque}(d,e)}, we used the video data of the two cameras to fit the 3D curtain surface at $30\,\mathrm{Hz}$ on a mesh aligned with the ink grid.
The fit minimizes a loss combining resistance to stretching and shear, a bending penalty, strip-and-clip gravity, rod pinning, and image-projection residuals across both cameras where synchronized and on the available single camera otherwise.
Hidden parts are filled in by the physical terms (Supplemental Material \hyperref[sec:si_exp_3d]{Sec.~\ref*{sec:si_exp_3d}}~\cite{SM}).
From the reconstructed centerline $\delta(z)$, we recover $\Delta p(z)$ in \hyperref[fig:prl_torque]{Fig.~\ref*{fig:prl_torque}(d)} via the gravity-tensioned curtain equation and weighted least squares with smoothing,
\begin{equation}
\frac{\mathrm{d}}{\mathrm{d}z}\!\bigl[\mathcal{T}(z)\,\delta'(z)\bigr] = \Delta p(z),
\label{eq:em_pressure}
\end{equation}
where $\mathcal{T}(z) = g[m_{\mathrm{hem}} + \rho_s(z - z_{\mathrm{hem}})]$ is the gravity tension for a free hem ($\delta'(z_{\mathrm{hem}}) = 0$) pinned at the rod ($\delta(z_{\mathrm{rod}}) = 0$), and $\overline{\Delta p}$ in \hyperref[fig:prl_torque]{Fig.~\ref*{fig:prl_torque}(f)} is the height average of the recovered profile (Supplemental Material \hyperref[sec:si_exp_pressure]{Sec.~\ref*{sec:si_exp_pressure}}~\cite{SM}).
The superimposed photos in \hyperref[fig:prl_hero]{Fig.~\ref*{fig:prl_hero}(d)} come from an earlier experiment using a single camera with a better view and three extra binder clips (hot SCE: $47^\circ\mathrm{C}$ water; reverse SCE: $24.5^\circ\mathrm{C}$ water in a $33^\circ\mathrm{C}$ bathroom; Supplemental Material \hyperref[sec:si_exp]{Sec.~\ref*{sec:si_exp}}~\cite{SM}).
Because of the sliding glass door on the left and the showerhead in the back corner, the shower stall becomes asymmetric.
This tends to produce hem yaw, up to $54^\circ$ at high flow rate (see interactive 3D viewer on Zenodo~\cite{Bore2026}), and is something that the 2D model cannot capture.

\section{3D CFD--FSI methods}
\label{app:cfd}
All 109 3D simulations were performed in OpenFOAM~v2506~\cite{Weller1998} inside the bathroom-and-stall geometry of \hyperref[fig:prl_setup]{Fig.~\ref*{fig:prl_setup}(b)}.
The far wall is an open pressure boundary, except in the closed isothermal bathroom check.
Production runs solve the unsteady Boussinesq equations in \texttt{buoyantBoussinesqPimpleFoam} with $k$--$\omega$ shear-stress transport (SST)~\cite{Menter1994} and grid-independent continuum spray sources on structured hexahedral meshes (baseline mesh: $123\mathrm{k}$ cells).
For the evaporation analysis in \hyperref[fig:prl_hero]{Fig.~\ref*{fig:prl_hero}(f)}, we use compressible Euler--Lagrange \texttt{reactingParcelFoam} with a discrete-droplet spray and coarse-grid $81\mathrm{k}$ wall-adapting local eddy-viscosity (WALE) large-eddy simulation (LES)~\cite{Nicoud1999}.
The turbulence-model checks use coarse-grid $326\mathrm{k}$ WALE LES.

For flexible curtains, a custom moving-mesh solver couples the pressure difference $\Delta p(y,z,t)$ across the curtain to a 2D gravity-tensioned curtain under the small-deflection approximation (Supplemental Material \hyperref[sec:si_verification]{Sec.~\ref*{sec:si_verification}}~\cite{SM}).
At each step, the curtain is solved to quasistatic equilibrium and mesh nodes slide along $x$ up to a $3.5\,\mathrm{cm}$ minimum-gap stop ahead of the bather.
The horizontal fluid pressure force matches the applied structural load within $0.4\%$ (Supplemental Material \hyperref[sec:si_forcebal]{Sec.~\ref*{sec:si_forcebal}}~\cite{SM}).

The benchmark in \hyperref[fig:prl_hero]{Fig.~\ref*{fig:prl_hero}(h)} comprises 53 flexible-curtain simulations in an open bathroom, 40 with a tucked hem and 13 with a free hem.
We varied water temperature, flow rate, curtain weight, gap widths, and bather clearance (one run has no bather).
We excluded the runs used to test sensitivity to transverse curtain tension and droplet deceleration.
Full parameters, 3D parameter checks, and run summaries are given in Supplemental Material Secs.~\ref{sec:si_params}--\ref{sec:si_verification}, \ref{sec:si_audit}, and Tables~\ref{tab:prl_params}--\ref{tab:si_checks} and~\ref{tab:si_audit}~\cite{SM}.

\section{Verification, sensitivity, and limitations}
\label{app:verification}
To test the validity of our predictions, \hyperref[fig:prl_robustness]{Fig.~\ref*{fig:prl_robustness}} quantifies three sources of uncertainty: numerical and modeling choices in 3D CFD--FSI, experimental reconstruction errors, and parameter sensitivity of the 2D model.

First, 3D CFD--FSI relies on modeling choices that could alter SCE, but across all checks in \hyperref[fig:prl_robustness]{Figs.~\ref*{fig:prl_robustness}(a--c)}, $\overline{\Delta p}$ stays close to parity (full tables and force-balance and solver checks in Supplemental Material \hyperref[sec:si_forcebal]{Sec.~\ref*{sec:si_forcebal}} and Tables~\ref{tab:si_checks} and~\ref{tab:si_audit}~\cite{SM}).
Overall, the scatter is comparable to the ${\sim}0.02\,\mathrm{Pa}$ averaging uncertainty from turbulent fluctuations.

Second, we quantify experimental deflection uncertainty in \hyperref[fig:prl_robustness]{Figs.~\ref*{fig:prl_robustness}(d--e)}.
In general, the front camera measures hem deflections more accurately than the side camera (\hyperref[fig:prl_robustness]{Fig.~\ref*{fig:prl_robustness}(d)}). The four contributions to deflection measurement uncertainty in \hyperref[fig:prl_robustness]{Fig.~\ref*{fig:prl_robustness}(e)} have similar magnitude, giving a total uncertainty of $0.32\,\mathrm{cm}$.
Flow rates, temperatures, curtain weight, and geometry carry additional measurement uncertainties.

Third, while our 2D model has zero parameters fitted to 3D CFD--FSI, some of its parameters cannot be measured, and carry uncertainties.
In \hyperref[fig:prl_robustness]{Figs.~\ref*{fig:prl_robustness}(f--h)}, we test the three parameters with the most uncertainty ($\eta_b$, $K_{\mathrm{loop}}$, and $C_d$; extracted from 3D runs in Supplemental Material \hyperref[sec:si_closures]{Sec.~\ref*{sec:si_closures}}~\cite{SM}).
The deflection RMSD varies modestly across the range of $\eta_b$ inferred from 3D runs (\hyperref[fig:prl_robustness]{Fig.~\ref*{fig:prl_robustness}(f)}), is most sensitive to $K_{\mathrm{loop}}$ (\hyperref[fig:prl_robustness]{Fig.~\ref*{fig:prl_robustness}(g)}), and varies modestly between the cold and hot values of $C_d$ (\hyperref[fig:prl_robustness]{Fig.~\ref*{fig:prl_robustness}(h)}).
Although the 2D model is independent of 3D fits, the two approaches share modeling assumptions.
Both our 2D model and production 3D CFD--FSI runs adopt a dry continuum spray with fixed droplet size, which we test separately in \hyperref[fig:prl_robustness]{Fig.~\ref*{fig:prl_robustness}(b)}, showing little difference against a polydisperse evaporating discrete-droplet spray. Other shared assumptions cannot be separated within our 2D--3D comparison, notably Ranz--Marshall droplet heat transfer~\cite{Ranz1952b}, droplet speeds near $v_t$ in most runs, and the linear gravity-tensioned curtain equation.

Several additional physical effects are not represented in our models. First, wetting on curtains from splashes can make them heavier, reducing deflection, and our small-deflection curtain model ignores the fixed length of the curtain.
Second, clinging is not resolved in our 3D CFD--FSI; adding surface tension to the simulation would simply enforce the wet capillary adhesion we already infer from our pressure-magnitude argument.
Furthermore, attachment and release thresholds also depend on wetted area and peel mechanics~\cite{Kendall1975,Bico2018}.
Third, our bather is a simplified stationary geometry, and realistic body shapes or movement could alter the local flow.
These effects may matter quantitatively, but they should not change the qualitative picture.

\clearpage
\onecolumngrid
\makeatletter
\let\@hangfrom@section\saved@hangfrom@section
\let\@sectioncntformat\saved@sectioncntformat
\renewcommand{\p@subsection}{}%
\makeatother
\counterwithout{equation}{section}
\setcounter{equation}{0}
\setcounter{figure}{0}
\setcounter{section}{0}
\setcounter{secnumdepth}{2}
\renewcommand{\thesection}{S\arabic{section}}
\renewcommand{\thesubsection}{S\arabic{section}.\arabic{subsection}}
\renewcommand{\thefigure}{S\arabic{figure}}
\renewcommand{\thetable}{S\arabic{table}}
\renewcommand{\theequation}{S\arabic{equation}}
\renewcommand{\theHequation}{S\arabic{equation}}
\renewcommand{\theHfigure}{S\arabic{figure}}
\renewcommand{\theHtable}{S\arabic{table}}
\begin{center}
  {\large\bfseries Supplemental Material for:\\Resolving and Reversing the Shower Curtain Effect}\\[6pt]
  Sigbj\o rn L\o land Bore\\[2pt]
  {\small\itshape Hylleraas Centre for Quantum Molecular Sciences, Department of Chemistry, University of Oslo, PO Box 1033 Blindern, 0315 Oslo, Norway}
\end{center}
\vspace{6pt}
\section{2D Model for SCE}
\label{sec:si_params}
Table~\ref{tab:prl_params} lists the parameters for the 2D model.

\begin{table}[!htp]
\centering
\caption{\textbf{Parameters for the 2D model.} We vary with respect to standard shower conditions ($40^\circ\mathrm{C}$, $9\,\mathrm{L/min}$, tucked PEVA), with parentheses denoting sweeps or alternative cases.}
\label{tab:prl_params}
\small
\setlength{\tabcolsep}{4.5pt}
\renewcommand{\arraystretch}{1.14}
\begin{tabularx}{\textwidth}{@{}>{\raggedright\arraybackslash}p{0.245\textwidth}l>{\raggedright\arraybackslash}p{0.24\textwidth}>{\raggedright\arraybackslash}X@{}}
\toprule
Parameter & Symbol & Value (sweep) & Basis / source \\
\midrule
\multicolumn{4}{@{}l}{\textit{Shower controls and curtain properties (prescribed inputs)}} \\
Water / bathroom temperature & $T_w,\,T_{\mathrm{room}}$ & $40^\circ\mathrm{C}$ ($5\text{--}48^\circ\mathrm{C}$), $25^\circ\mathrm{C}$ & Typical residential hot shower and warm bathroom \\
Volumetric flow rate & $Q$ & $9.0\,\mathrm{L/min}$ ($5\text{--}20\,\mathrm{L/min}$) & Typical residential showerhead flow rate \\
Curtain mass per area & $\rho_s$ & $0.10\,\mathrm{kg/m^2}$ ($0.06\text{--}0.35$) & Thin vinyl / PEVA film to heavy canvas \\
Bottom-hem mass per length & $m_{\mathrm{hem}}$ & $0.02\,\mathrm{kg/m}$ ($0.02\text{--}0.30$) & Standard PEVA to weighted commercial hem specs \\
\midrule[0.25pt]
\multicolumn{4}{@{}l}{\textit{Stall and bather geometry (direct domain dimensions)}} \\
Stall depth, width \& ceiling & $L,\,W,\,H_{\mathrm{ceil}}$ & $1.0,\,1.0,\,2.4\,\mathrm{m}$ & Nominal residential shower stall \\
Curtain \& spray fall heights & $H,\,H_{\mathrm{rod}},\,H_s$ & $2.0$ ($1.92$ free), $2.0$, $1.80\,\mathrm{m}$ & Standard $2.0\,\mathrm{m}$ rod, showerhead $1.85\,\mathrm{m}$ ($h_{\mathrm{bot}}=8\,\mathrm{cm}$ free) \\
Side gap \& top outflow area & $w_{\mathrm{gap}},\,A_{\mathrm{out}}$ & $3\,\mathrm{cm}$ ($8,12\,\mathrm{cm}$), $0.20\,\mathrm{m}^2$ & Wall gaps; half of the open top area $\tfrac{1}{2}W(H_{\mathrm{ceil}}-H_{\mathrm{rod}})$ for top outflow \\
Bather \& stop clearances & $d_{\mathrm{clear}},\,d_{\mathrm{stop}}$ & $0.37$ ($0.25, 0.50$), $0.335\,\mathrm{m}$ & Curtain ($0.99\,\mathrm{m}$) minus bather front ($0.62\,\mathrm{m}$); $3.5\,\mathrm{cm}$ min.-gap stop \\
\midrule[0.25pt]
\multicolumn{4}{@{}l}{\textit{Air--water properties and effective parameters}} \\
Air density \& specific heat & $\rho_a,\,c_{p,a}$ & $1.184\,\mathrm{kg/m^3}$, $1005\,\mathrm{J/(kg\,K)}$ & Standard dry air at $25^\circ\mathrm{C}$, $1\,\mathrm{atm}$ \\
Air conductivity, viscosity, $\mathrm{Pr}$ & $k_a,\,\nu_a,\,\mathrm{Pr}$ & $0.0260\,\mathrm{W/(m\,K)}$, $1.56{\times}10^{-5}\,\mathrm{m^2/s}$, $0.71$ & Standard dry air at $25^\circ\mathrm{C}$, $1\,\mathrm{atm}$ \\
Water density \& specific heat & $\rho_w,\,c_{p,w}$ & $997\,\mathrm{kg/m^3}$, $4184\,\mathrm{J/(kg\,K)}$ & Standard liquid water at $25^\circ\mathrm{C}$ \\
Latent heat \& vapor factor & $h_{\mathrm{fg}},\,\epsilon_v$ & $2.44\,\mathrm{MJ/kg}$, $0.608$ & Standard water at $25^\circ\mathrm{C}$; $\epsilon_v=M_{\mathrm{dry}}/M_{\mathrm{H_2O}}-1$ \\
Mean droplet diameter \& terminal speed & $d,\,v_t$ & $1.0\,\mathrm{mm}$, $4.03\,\mathrm{m/s}$ & Nominal $1.0\,\mathrm{mm}$ droplets; free-fall terminal speed \cite{Gunn1949}\textsuperscript{a} \\
Droplet Nusselt / heat coeff. & $\mathrm{Nu}_d,\,h_d$ & $10.6$, $276\,\mathrm{W/(m^2\,K)}$ & Ranz--Marshall correlation at $\mathrm{Re}_d=v_t d/\nu_a=258$ \cite{Ranz1952b} \\
Discharge \& loop-loss coeffs. & $C_d,\,K_{\mathrm{loop}}$ & $0.611$, $5.26$ ($5.21$ free; $7.74$ / $10.07$ wide) & Kirchhoff $\pi/(\pi+2)$ \cite{Kirchhoff1869} (Eq.~\eqref{eq:em_torricelli}); loss model $N_{\mathrm{bend}}(1+C_d A_{\mathrm{side}}/A_{\mathrm{up}})^2$ ($N_{\mathrm{bend}}=4$) \\
\midrule[0.25pt]
\multicolumn{4}{@{}l}{\textit{Derived model values under standard shower conditions}} \\
Vented buoyancy factor & $\eta_b$ & $0.79$ ($0.44$ free; $0.46$ / $0.34$ wide) & Neutral-pressure-plane balance (Eq.~\eqref{eq:prl_etab}; $C_d$ cancels) \cite{Linden1999} \\
Mean vortex suction \& speed & $P_v,\,U_v$ & $0.125\,\mathrm{Pa}$, $0.65\,\mathrm{m/s}$ & Droplet-force balance (main-text Eq.~\eqref{eq:prl_vortex}; $F_w=0.655\,\mathrm{N}$) \\
Stall air temp.\ difference \& $\mathrm{Ri}_s$ & $\Delta T_{\mathrm{in}},\,\mathrm{Ri}_s$ & $+6.87\,\mathrm{K}$ ($-6.87\,\mathrm{K}$ at $10^\circ\mathrm{C}$), $+1.69$ & Self-consistent NTU balance (Eqs.~\eqref{eq:prl_dT}--\eqref{eq:em_qex}; $Q_{\mathrm{ex}}=0.110\,\mathrm{m^3/s}$) \\
\bottomrule
\end{tabularx}

\vspace{3pt}
\parbox{\textwidth}{\raggedright\footnotesize\textsuperscript{a}Discrete-droplet \texttt{reactingParcelFoam} runs (End Matter Fig.~\ref{fig:prl_robustness}(b)) inject a polydisperse Rosin--Rammler spray ($d\in[0.3,1.8]\,\mathrm{mm}$, $d_0=0.95\,\mathrm{mm}$, $n=2.5$, Sauter mean $d_{32}=0.745\,\mathrm{mm}$) alongside a matched monodisperse $d=0.745\,\mathrm{mm}$ run.}
\end{table}

\subsection{Vortex suction}
\label{sec:si_vortex}
We first analyze SCE from a flow perspective, where the shower creates a flow dictated by the steady inviscid Euler equation
\begin{equation}
\rho_a(\mathbf{u}\cdot\nabla)\mathbf{u} = -\nabla p_v,
\label{eq:em_euler}
\end{equation}
where $\rho_a$ is the air density, $\mathbf{u}$ is the air velocity, and $p_v$ is the flow-induced pressure.
We consider the spray-driven vortex depicted in main-text Fig.~\ref{fig:prl_hero}(a).
Introducing the streamfunction $\psi$ with $\mathbf{u}=(\psi_z,-\psi_x)$ and taking the curl of Eq.~\eqref{eq:em_euler}, we find the vorticity equation
\begin{equation}
\psi_z \frac{\partial(\nabla^2\psi)}{\partial x} - \psi_x \frac{\partial(\nabla^2\psi)}{\partial z} = 0.
\label{eq:em_vort}
\end{equation}
By insertion we can show that
\begin{equation}
\psi(x,z) = \frac{L U_v}{\pi}\sin\!\left(\frac{\pi x}{L}\right)\sin\!\left(\frac{\pi z}{H}\right),
\label{eq:em_psi}
\end{equation}
satisfies Eq.~\eqref{eq:em_vort} and boundary conditions $\psi=0$ on $x\in\{0,L\}$, $z\in\{0,H\}$, with maximum speed $U_v$ along the curtain.
Substituting Eq.~\eqref{eq:em_psi} directly into Eq.~\eqref{eq:em_euler} and integrating yields:
\begin{equation}
p_v(x,z) = p_0 + \frac{1}{4}\rho_a U_v^2\left[\left(\frac{L}{H}\right)^{\!2}\cos\!\left(\frac{2\pi x}{L}\right) + \cos\!\left(\frac{2\pi z}{H}\right)\right].
\label{eq:em_pv}
\end{equation}
At the curtain ($x=L$), with $p_v = p_{\mathrm{atm}}$ at the top edge and $\tilde{z}$ the height above the hem in units of $H$, the curtain pressure difference is:
\begin{equation}
\Delta p_v(z) = p_v(L,z) - p_{\mathrm{atm}}
              = -\frac{1}{2}\rho_a U_v^2 \sin^2\!\left(\pi\tilde{z}\right),
\label{eq:em_dpv}
\end{equation}
with mean vortex suction $P_v = \overline{|\Delta p_v|} = \tfrac{1}{4}\rho_a U_v^2$.

For a vortex with its axis parallel to the curtain, Eq.~\eqref{eq:em_dpv} coincides with Bernoulli's relation along the outer streamline at $x=L$.
However, the same profile follows independently of vortex orientation.
Rotating the vortex axis perpendicular to the curtain, as in Schmidt's bathtub shower~\cite{Schmidt2001}, replaces $(x,L)$ by $(y,W)$ in Eqs.~\eqref{eq:em_psi}--\eqref{eq:em_pv} so that the curtain faces the vortex core directly.
Averaging across the curtain width eliminates the $\cos(2\pi y/W)$ term, giving $\langle p_v\rangle_y(z) = p_0 + \tfrac{1}{4}\rho_a U_v^2\cos(2\pi z/H)$, and matching the mean open-top pressure $\langle p_v\rangle_y(H)=p_{\mathrm{atm}}$ reproduces Eq.~\eqref{eq:em_dpv} identically.

Different choices for showerhead placement lead to different boundary conditions for setting the pressure constant $p_0$, shifting $\Delta p_v$ uniformly along the curtain. Fixing $p_0$ at the top edge of the curtain, as above, is therefore a modeling choice.
Alternatively, one could require the pressure to average to $p_{\mathrm{atm}}$ over the whole open top.
While nothing changes for a vortex axis perpendicular to the curtain, for a parallel vortex it lowers the mean vortex suction from $P_v$ to $P_v[1-(L/H)^2]$.

The vortex speed can be related to the shower spray as follows.
The driving pressure for the vortex, caused by gravity acting on water droplets from the shower, is
\begin{equation}
\Delta p_{\mathrm{drive}} = \frac{2\rho_w Q g H_s}{v_t L W},
\label{eq:em_Fw}
\end{equation}
where $F_w = \rho_w Q g H_s / v_t$ is the downward droplet force ($\rho_w$ water density, $Q$ volumetric flow rate, $g$ gravity, $H_s$ spray fall height, $v_t$ terminal speed of millimeter-sized water droplets~\cite{Gunn1949}) and $\tfrac{1}{2}LW$ is half the stall floor area (the downward spray half of the vortex loop, giving the factor of $2$).
This driving pressure is balanced at steady state by turbulent loop losses~\cite{Idelchik1986}:
\begin{equation}
\Delta p_{\mathrm{loss}} = K_{\mathrm{loop}}\,\frac{1}{2}\rho_a U_v^2,
\label{eq:em_vortex}
\end{equation}
where we model the loss as $K_{\mathrm{loop}} = N_{\mathrm{bend}}\bigl(1 + C_d A_{\mathrm{side}}/A_{\mathrm{up}}\bigr)^2$. Here $N_{\mathrm{bend}} = 4$ counts the sharp $90^\circ$ turns around the vortex loop, each costing about one dynamic pressure~\cite{Idelchik1986}.
The factor $1 + C_d A_{\mathrm{side}}/A_{\mathrm{up}}$ accounts for air bypassing through the side gaps, with $A_{\mathrm{side}} = \int_{h_{\mathrm{bot}}}^{H_{\mathrm{rod}}} w_s(z)\,\mathrm{d}z$ (combined side-gap width $w_s(z)$ from the hem at $h_{\mathrm{bot}}$ to the rod at $H_{\mathrm{rod}} = h_{\mathrm{bot}} + H$, reducing to $2 w_{\mathrm{gap}} H$ for constant side gaps), $A_{\mathrm{up}} = \tfrac{1}{2}LW$, and $C_d = \pi/(\pi+2)$ from Eq.~\eqref{eq:em_torricelli}.
Equating Eqs.~\eqref{eq:em_Fw} and \eqref{eq:em_vortex} with $P_v = \tfrac{1}{4}\rho_a U_v^2$ yields main-text Eq.~\eqref{eq:prl_vortex}.

The 2D model assumes that the spray drives the descending branch of the vortex and neglects the $10^\circ$ tilt from vertical used in 3D CFD--FSI.
At larger angles, droplets striking the curtain can push it outward.
We omit this direct force because it depends on how much of the spray the bather intercepts.

\subsection{Vented thermal buoyancy and heat balance}
\label{sec:si_buoyancy}
\begin{figure}[t]
\centering
\includegraphics{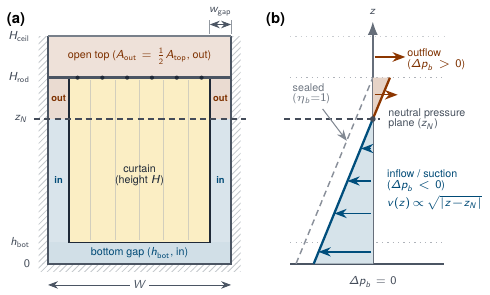}
\caption{\textbf{Vented thermal buoyancy.}
\textbf{(a)}~Openings in the curtain plane ($x=L$), divided by the neutral pressure plane $z_N$.
\textbf{(b)}~Thermal buoyancy pressure profile.}
\label{fig:em_venting}
\end{figure}

We then analyze SCE from a thermal buoyancy perspective, modeling how the pressure inside the shower stall is affected by changes in temperature using the hydrostatic balance equation
\begin{equation}
\frac{\mathrm{d}p}{\mathrm{d}z} = -\rho g,
\label{eq:em_hydro}
\end{equation}
where $p$ is the hydrostatic pressure and $\rho$ is the local air density.
We consider thermal buoyancy in main-text Fig.~\ref{fig:prl_hero}(b).
Integrating the hydrostatic balance Eq.~\eqref{eq:em_hydro} between uniform stall air ($\rho_{\mathrm{in}}$) and bathroom air ($\rho_a$) for sealed side and bottom gaps (open at the top $z = H_{\mathrm{rod}}$) gives:
\begin{equation}
\Delta p_b^{(0)}(z) = (\rho_{\mathrm{in}} - \rho_a)(H_{\mathrm{rod}} - z)\,g.
\end{equation}
Because bathroom air is at temperature $T_{\mathrm{room}}$ and atmospheric pressure (with stall pressure changes of ${\sim}0.3\,\mathrm{Pa} \ll p_{\mathrm{atm}}$), the stall air behaves as an ideal gas at constant pressure ($\rho \propto 1/T$):
\begin{equation}
\frac{\rho_{\mathrm{in}} - \rho_a}{\rho_a}
= \frac{T_{\mathrm{room}}}{T_{\mathrm{room}} + \Delta T_{\mathrm{in}}} - 1
\approx -\frac{\Delta T_{\mathrm{in}}}{T_{\mathrm{room}}},
\label{eq:em_idealgas}
\end{equation}
yielding
\begin{equation}
\Delta p_b^{(0)}(z) \approx -\rho_a g\,\frac{\Delta T_{\mathrm{in}}}{T_{\mathrm{room}}}\,(H_{\mathrm{rod}} - z).
\end{equation}
Now, in a shower the curtain is often hanging in midair, or due to SCE, the sides of the curtain get exposed to the air, so we must take into account venting through all openings, as illustrated in Fig.~\ref{fig:em_venting}.
The corrected pressure accounting for venting is given by:
\begin{equation}
\Delta p_b(z) = -\rho_a g\,\frac{\Delta T_{\mathrm{in}}}{T_{\mathrm{room}}}\,(z_N - z),
\label{eq:em_dpb_vent}
\end{equation}
where $z_N$ is the neutral pressure plane where $\Delta p_b = 0$~\cite{Linden1999}.
The speed at which venting happens can be approximated by Torricelli's orifice relation~\cite{Linden1999}:
\begin{equation}
v(z) \approx C_d\sqrt{2 g\,\frac{|\Delta T_{\mathrm{in}}|}{T_{\mathrm{room}}}\,|z - z_N|},
\label{eq:em_torricelli}
\end{equation}
where $C_d = \pi/(\pi+2) \approx 0.61$~\cite{Kirchhoff1869} is the orifice discharge coefficient, an effective downscaling due to the jet curving inward.
At steady state, the inflow below $z_N$ equals the outflow above $z_N$. We denote this common flow rate by $Q_{\mathrm{stack}}$:
\begin{equation}
\begin{aligned}
Q_{\mathrm{stack}}
&= \int_{h_{\mathrm{bot}}}^{z_N} w_s(z) v(z)\,\mathrm{d}z + A_{\mathrm{bot}}\,v(0) \\
&= A_{\mathrm{out}}\,v(H_{\mathrm{rod}}) + \int_{z_N}^{H_{\mathrm{rod}}} w_s(z) v(z)\,\mathrm{d}z,
\end{aligned}
\label{eq:em_qstack_int}
\end{equation}
where $A_{\mathrm{bot}} = W_{\mathrm{curt}} h_{\mathrm{eff}}$ is the bottom opening area across a curtain of width $W_{\mathrm{curt}}$ (reducing to $W h_{\mathrm{bot}}$ for a full-width curtain with constant bottom gap $h_{\mathrm{bot}}$), and $A_{\mathrm{out}} = \tfrac{1}{2}A_{\mathrm{top}}$ is the top outflow area (Fig.~\ref{fig:em_venting}, with $A_{\mathrm{top}} = W(H_{\mathrm{ceil}} - H_{\mathrm{rod}})$ under a bathroom ceiling or $LW$ for an open-top glass shower stall).
For constant gaps ($w_s = 2 w_{\mathrm{gap}}$, $h_{\mathrm{eff}} = h_{\mathrm{bot}}$, $W_{\mathrm{curt}} = W$), inserting Eq.~\eqref{eq:em_torricelli} and integrating gives:
\begin{equation}
\frac{Q_{\mathrm{stack}}}{C_d\sqrt{2 g|\Delta T_{\mathrm{in}}|/T_{\mathrm{room}}}}
= \tfrac{2}{3} w_s (z_N - h_{\mathrm{bot}})^{3/2} + W h_{\mathrm{bot}}\sqrt{z_N}
= A_{\mathrm{out}}\sqrt{H_{\mathrm{rod}} - z_N} + \tfrac{2}{3} w_s (H_{\mathrm{rod}} - z_N)^{3/2}.
\label{eq:em_zn}
\end{equation}
Equation~\eqref{eq:em_zn} is an implicit equation, which we can solve numerically for a given geometry.
How the gaps behave as the curtain deflects depends on the stall geometry.
In our 3D stall, the side walls are perpendicular to the curtain above a flat floor, so the curtain slides along the walls and floor and $w_s(z) = 2 w_{\mathrm{gap}}$ and $h_{\mathrm{eff}} = h_{\mathrm{bot}}$ stay constant. In our experimental glass shower stall, the curtain hangs in a doorway above a raised rim; approximating both sides symmetrically as a flat doorway frame, deflecting out of the doorway plane widens the gaps to $w_s(z) = \sqrt{w_L^2 + \delta(z)^2} + \sqrt{w_R^2 + \delta(z)^2}$ and $h_{\mathrm{eff}} = \sqrt{h_{\mathrm{bot}}^2 + \delta(h_{\mathrm{bot}})^2}$, where $w_L$ and $w_R$ are the side gaps at rest. We then iterate Eq.~\eqref{eq:em_qstack_int}, $A_{\mathrm{side}}$, $A_{\mathrm{tot}}$, and main-text Eq.~\eqref{eq:prl_dmax} together until they converge.
The vented buoyancy factor, deciding how much of the buoyancy survives venting, is given by:
\begin{equation}
\eta_b = \frac{\overline{\Delta p_b}}{\overline{\Delta p_b^{(0)}}}
       = \frac{2 z_N - (H_{\mathrm{rod}} + h_{\mathrm{bot}})}{H},
\label{eq:prl_etab}
\end{equation}
where $H = H_{\mathrm{rod}} - h_{\mathrm{bot}}$ is the curtain height, and Eq.~\eqref{eq:em_dpb_vent} enters directly as main-text Eq.~\eqref{eq:prl_buoy} with mean buoyancy suction $P_b = \tfrac{1}{2}\eta_b \rho_a g H \Delta T_{\mathrm{in}} / T_{\mathrm{room}}$.

Now, the temperature of the air in the shower will be different from the water temperature; we can estimate this air temperature from the water temperature and bathroom temperature via heat balance:
\begin{equation}
h_d A_{\mathrm{drops}}(T_w - T_{\mathrm{in}})
= \rho_a c_{p,a}\,Q_{\mathrm{ex}}(T_{\mathrm{in}} - T_{\mathrm{room}}),
\label{eq:em_heatbal}
\end{equation}
where $h_d$ is the droplet convective heat-transfer coefficient~\cite{Ranz1952b}, $A_{\mathrm{drops}} = 6 Q H_s/(v_t d)$ is the airborne droplet surface area (diameter $d$), $c_{p,a}$ is the air specific heat, and $Q_{\mathrm{ex}}$ is the one-way air-exchange rate.
Solving for $\Delta T_{\mathrm{in}} = T_{\mathrm{in}} - T_{\mathrm{room}}$ gives
\begin{equation}
\Delta T_{\mathrm{in}} = \frac{\mathrm{NTU}}{1 + \mathrm{NTU}}\,(T_w - T_{\mathrm{room}}),
\label{eq:prl_dT}
\end{equation}
where $\mathrm{NTU}$ is the number of transfer units:
\begin{equation}
\mathrm{NTU} = \frac{h_d A_{\mathrm{drops}}}{\rho_a c_{p,a}\,Q_{\mathrm{ex}}}.
\label{eq:em_ntu}
\end{equation}
Because the vortex and buoyancy pressures add and orifice flow scales as $\sqrt{|\Delta p|}$, we model the combined one-way air-exchange rate by adding the vortex-driven exchange $\tfrac{1}{2} C_d A_{\mathrm{tot}} U_v$ (half the openings carrying inflow) and venting flow $Q_{\mathrm{stack}}$ in quadrature~\cite{Hunt1999}:
\begin{equation}
Q_{\mathrm{ex}} = \sqrt{\bigl(\tfrac{1}{2} C_d A_{\mathrm{tot}} U_v\bigr)^2 + Q_{\mathrm{stack}}^2},
\label{eq:em_qex}
\end{equation}
where $A_{\mathrm{tot}} = A_{\mathrm{side}} + A_{\mathrm{bot}} + A_{\mathrm{top}}$ (reducing to $w_s H + W h_{\mathrm{bot}} + A_{\mathrm{top}}$ for constant gaps) is the total opening area.
Solving Eqs.~\eqref{eq:prl_dT}--\eqref{eq:em_qex} self-consistently for $\Delta T_{\mathrm{in}}$, together with $\eta_b$ (Eq.~\eqref{eq:prl_etab}) and $\Delta p_v(z)$ (Eq.~\eqref{eq:em_dpv}), gives the curtain pressure difference $\Delta p(z)$ from main-text Eqs.~\eqref{eq:prl_vortex} and \eqref{eq:prl_buoy}.

\subsection{Hanging-curtain deflection}
\label{sec:si_quadrature}
For a gravity-tensioned curtain with negligible elasticity (main-text Fig.~\ref{fig:prl_hero}(c)), we can model the deflection of the shower curtain $\delta(z)$ by the following ordinary differential equation:
\begin{subequations}
\begin{equation}
\frac{\mathrm{d}}{\mathrm{d}z}\!\left[\bigl(\rho_s g(z - h_{\mathrm{bot}}) + m_{\mathrm{hem}} g\bigr)\frac{\mathrm{d}\delta}{\mathrm{d}z}\right]
= \Delta p(z),
\label{eq:prl_curtain}
\end{equation}
where $\rho_s$ is the mass per area of the curtain, $m_{\mathrm{hem}}$ is the mass per length of the bottom hem, and $h_{\mathrm{bot}}$ is the bottom-gap height.
Depending on the shower curtain, we have two sets of boundary conditions:
\begin{equation}
\begin{aligned}
\text{Tucked:}\quad &\delta(0) = 0, \quad \delta(H) = 0, \\
\text{Free:}\quad &\left.\frac{\mathrm{d}\delta}{\mathrm{d}z}\right|_{z=h_{\mathrm{bot}}} = 0, \quad \delta(h_{\mathrm{bot}} + H) = 0.
\end{aligned}
\label{eq:prl_bcs}
\end{equation}
\end{subequations}
To derive the deflection profile (main-text Eq.~\eqref{eq:prl_dmax}), we introduce dimensionless height $\tilde{z} = (z - h_{\mathrm{bot}})/H \in [0,1]$ and weight ratio $\mu = m_{\mathrm{hem}}/(\rho_s H)$.
Because $z_N - h_{\mathrm{bot}} = \tfrac{1}{2}(1+\eta_b)H$, the curtain pressure difference from main-text Eqs.~\eqref{eq:prl_vortex} and \eqref{eq:prl_buoy} takes the form $\Delta p(\tilde{z}) = -P_v[f_v(\tilde{z}) + \mathrm{Ri}_s\,f_b(\tilde{z})]$ with unit-mean profiles $f_v(\tilde{z}) = 2\sin^2(\pi\tilde{z})$ and $f_b(\tilde{z}) = 1 + (1 - 2\tilde{z})/\eta_b$ (reducing to $2(1-\tilde{z})$ in the sealed limit $\eta_b = 1$).
By linearity of Eq.~\eqref{eq:prl_curtain}, $\delta(\tilde{z}) = [P_v H / (\rho_s g (1+\mu))][\phi_v(\tilde{z}) + \mathrm{Ri}_s\,\phi_b(\tilde{z})]$, where each shape $\phi_\alpha$ ($\alpha \in \{v,b\}$) satisfies
\begin{equation}
-\frac{\mathrm{d}}{\mathrm{d}\tilde{z}}\!\left[(\tilde{z}+\mu)\frac{\mathrm{d}\phi_\alpha}{\mathrm{d}\tilde{z}}\right]
= (1+\mu)\,f_\alpha(\tilde{z}).
\label{eq:em_dimless_ode}
\end{equation}
Integrating Eq.~\eqref{eq:em_dimless_ode} once over dimensionless height gives
\begin{equation}
\begin{aligned}
-(\tilde{z}+\mu)\frac{\mathrm{d}\phi_\alpha}{\mathrm{d}\tilde{z}}
&= (1+\mu)\,q_\alpha(\tilde{z}) + C_1, \\
q_\alpha(\tilde{z}) &= \int_0^{\tilde{z}}\!f_\alpha(\xi)\,\mathrm{d}\xi,
\end{aligned}
\end{equation}
and dividing by $-(\tilde{z}+\mu)$ and integrating again yields
\begin{equation}
\begin{aligned}
\phi_\alpha(\tilde{z}) &= C_2 - (1+\mu)\,I_\alpha(\tilde{z}) - C_1\ln\!\left(1 + \frac{\tilde{z}}{\mu}\right), \\
I_\alpha(\tilde{z}) &= \int_0^{\tilde{z}}\!\frac{q_\alpha(\xi)}{\xi+\mu}\,\mathrm{d}\xi.
\end{aligned}
\end{equation}
Applying the boundary conditions in Eq.~\eqref{eq:prl_bcs} on $\tilde{z}\in[0,1]$ determines $C_1$ and $C_2$, yielding:
\begin{subequations}
\begin{align}
\phi_{\alpha,\mathrm{tuck}}(\tilde{z}) &= (1+\mu)\left[\frac{\ln(1+\tilde{z}/\mu)}{\ln(1+1/\mu)}\,I_\alpha(1) - I_\alpha(\tilde{z})\right],  \\
\phi_{\alpha,\mathrm{free}}(\tilde{z}) &= (1+\mu)\bigl[I_\alpha(1) - I_\alpha(\tilde{z})\bigr], 
\end{align}
\end{subequations}
which combine linearly to give main-text Eq.~\eqref{eq:prl_dmax}.
Defining $\Phi_v(\mu) = \max_{\tilde{z}\in[0,1]}\phi_v$ and $\Phi_b(\mu,\eta_b) = \max_{\tilde{z}\in[0,1]}\phi_b$, the maximum vortex and buoyancy deflections are $\delta_v = [P_v H / (\rho_s g(1+\mu))]\,\Phi_v$ and $\delta_b = [P_b H / (\rho_s g(1+\mu))]\,\Phi_b$, giving $\delta_b/\delta_v = (\Phi_b/\Phi_v)\,\mathrm{Ri}_s$.
For $\delta_b \ge 0$, both terms peak at the bottom hem ($\tilde{z}=0$) for a free hem, so $\delta_{\max} = \delta_v + \delta_b$ is exact; for a tucked hem, the sum of the separate maxima $\delta_v + \delta_b$ approximates the full-profile maximum deflection $\delta_{\max}$ within $4\%$ (maximum across tucked benchmark runs with $\mathrm{Ri}_s \ge 0$), giving main-text Eq.~\eqref{eq:prl_phases}.
For $\delta_b < 0$ on a free hem, $\delta_b/\delta_v = -1$ marks where the bottom hem $\delta(h_{\mathrm{bot}})$ crosses zero.

\subsection{Evaporative density cancellation}
\label{sec:si_evap}
For evaporation, we calculate each of the two effects separately.
Starting with the vapor-density effect, the change in stall air density can be approximated as
\begin{equation}
\left(\frac{\Delta\rho}{\rho_a}\right)_{\mathrm{vap}}
\approx -\epsilon_v\,\Delta Y_v,
\label{eq:em_evap_vap}
\end{equation}
where $\epsilon_v = M_{\mathrm{dry}}/M_{\mathrm{H_2O}} - 1 \approx 0.608$ ($M_{\mathrm{dry}} = 28.97\,\mathrm{g/mol}$ for dry air, $M_{\mathrm{H_2O}} = 18.02\,\mathrm{g/mol}$ for water vapor), and $\Delta Y_v \equiv Y_{v,\mathrm{in}} - Y_{v,\mathrm{room}}$ is the evaporative increase in stall water-vapor mass fraction.
From steady-state vapor mass balance between evaporating droplets and air exchange with the bathroom, we have
\begin{equation}
\rho_a Q_{\mathrm{ex}}\,\Delta Y_v = \dot{M}_{\mathrm{evap}},
\qquad
\Delta Y_v = \frac{\dot{M}_{\mathrm{evap}}}{\rho_a Q_{\mathrm{ex}}},
\label{eq:em_evap_Yv}
\end{equation}
where $\dot{M}_{\mathrm{evap}}$ is the total spray evaporation rate.
Considering now evaporative cooling, the density of the stall air changes with temperature as follows (see Eq.~\eqref{eq:em_idealgas}):
\begin{equation}
\left(\frac{\Delta\rho}{\rho_a}\right)_{\mathrm{cool}}
\approx -\frac{\Delta T_{\mathrm{evap}}}{T_{\mathrm{room}}},
\end{equation}
where $\Delta T_{\mathrm{evap}} = T_{\mathrm{in}}^{\mathrm{wet}} - T_{\mathrm{in}}^{\mathrm{dry}}$ is the evaporative shift in stall air temperature.
To obtain this, we calculate how much evaporation cools the droplets while being suspended before reaching the drain.
The conservation of energy for a single water droplet is given by
\begin{equation}
\begin{aligned}
m_d c_{p,w}\frac{\mathrm{d}T_d^{\mathrm{wet}}}{\mathrm{d}t}
&= -h_d A_d\bigl(T_d^{\mathrm{wet}} - T_{\mathrm{in}}^{\mathrm{wet}}\bigr) - \dot{m}_d h_{\mathrm{fg}}, \\
m_d c_{p,w}\frac{\mathrm{d}T_d^{\mathrm{dry}}}{\mathrm{d}t}
&= -h_d A_d\bigl(T_d^{\mathrm{dry}} - T_{\mathrm{in}}^{\mathrm{dry}}\bigr),
\end{aligned}
\label{eq:em_drop_full}
\end{equation}
where $m_d$, $A_d$, and $\dot{m}_d$ are the single-droplet mass, surface area, and evaporation rate, $T_d^{\mathrm{wet}}$ and $T_d^{\mathrm{dry}}$ are the droplet temperatures with and without evaporation, $c_{p,w}$ is the water specific heat, and $h_{\mathrm{fg}}$ is the latent heat of vaporization.
Subtracting the two equations in Eq.~\eqref{eq:em_drop_full} and dividing by $h_d A_d$, we obtain:
\begin{equation}
\tau_{\mathrm{th}}\frac{\mathrm{d}(\delta T_d)}{\mathrm{d}t} + \delta T_d
= \Delta T_{\mathrm{evap}} - \frac{\dot{m}_d h_{\mathrm{fg}}}{h_d A_d},
\label{eq:em_drop_ode}
\end{equation}
where $\delta T_d = T_d^{\mathrm{wet}} - T_d^{\mathrm{dry}}$ is the evaporative droplet cooling and the droplet thermal relaxation time is $\tau_{\mathrm{th}} = m_d c_{p,w}/(h_d A_d) = \rho_w c_{p,w} d/(6 h_d)$.
With $\delta T_d(0) = 0$ and constant $\dot{m}_d$, the solution to Eq.~\eqref{eq:em_drop_ode} is:
\begin{equation}
\delta T_d(t)
= \left(\Delta T_{\mathrm{evap}} - \frac{\dot{m}_d h_{\mathrm{fg}}}{h_d A_d}\right)\!
  \left(1 - e^{-t/\tau_{\mathrm{th}}}\right).
\end{equation}
Now, we obtain the average change in temperature of a droplet over the whole fall:
\begin{equation}
\overline{\delta T_d}
= \frac{1}{t_f}\int_0^{t_f}\!\delta T_d(t)\,\mathrm{d}t
= \alpha_a^{(0)}\!\left(\Delta T_{\mathrm{evap}} - \frac{\dot{m}_d h_{\mathrm{fg}}}{h_d A_d}\right),
\qquad
\alpha_a^{(0)}
= 1 - \frac{\tau_{\mathrm{th}}}{t_f}\!\left(1 - e^{-t_f/\tau_{\mathrm{th}}}\right),
\label{eq:em_alpha0}
\end{equation}
where $t_f = H_s/v_t$ is the droplet fall time.
Replacing $T_w$ with the flight-averaged droplet temperature $\overline{T_d}$ in Eq.~\eqref{eq:em_heatbal} and taking the wet-minus-dry difference yields
\begin{equation}
\rho_a c_{p,a} Q_{\mathrm{ex}}\,\Delta T_{\mathrm{evap}}
= h_d A_{\mathrm{drops}}\bigl(\overline{\delta T_d} - \Delta T_{\mathrm{evap}}\bigr).
\label{eq:em_evap_heatbal}
\end{equation}
Inserting Eq.~\eqref{eq:em_ntu} and Eq.~\eqref{eq:em_alpha0} into Eq.~\eqref{eq:em_evap_heatbal}, we obtain
\begin{equation}
\Delta T_{\mathrm{evap}}
= \mathrm{NTU}\left[\bigl(\alpha_a^{(0)} - 1\bigr)\Delta T_{\mathrm{evap}}
  - \alpha_a^{(0)}\frac{\dot{m}_d h_{\mathrm{fg}}}{h_d A_d}\right].
\end{equation}
Solving for $\Delta T_{\mathrm{evap}}$ using Eq.~\eqref{eq:em_ntu} and Eq.~\eqref{eq:em_evap_Yv} (with $\dot{m}_d/A_d = \dot{M}_{\mathrm{evap}}/A_{\mathrm{drops}}$), we obtain
\begin{equation}
\begin{aligned}
\Delta T_{\mathrm{evap}}
&= -\alpha_a\,\frac{h_{\mathrm{fg}}}{c_{p,a}}\,\Delta Y_v, \\
\alpha_a
&= \frac{\alpha_a^{(0)}}{1 + \bigl(1 - \alpha_a^{(0)}\bigr)\mathrm{NTU}}.
\end{aligned}
\label{eq:em_alpha}
\end{equation}
Therefore, evaporative cooling changes the air density by approximately:
\begin{equation}
\left(\frac{\Delta\rho}{\rho_a}\right)_{\mathrm{cool}}
\approx \alpha_a\,\frac{h_{\mathrm{fg}}}{c_{p,a} T_{\mathrm{room}}}\,\Delta Y_v.
\label{eq:em_evap_cool_final}
\end{equation}
In sum, adding Eqs.~\eqref{eq:em_evap_vap} and \eqref{eq:em_evap_cool_final} yields main-text Eq.~\eqref{eq:prl_evap}.

From Table~\ref{tab:prl_params}, exact cancellation in main-text Eq.~\eqref{eq:prl_evap} occurs at $\alpha_a^* = \epsilon_v c_{p,a} T_{\mathrm{room}} / h_{\mathrm{fg}} \approx 0.075$.
Evaluating Eqs.~\eqref{eq:em_alpha0} and~\eqref{eq:em_alpha} gives $\alpha_a / \alpha_a^* = 0.63$ at $d = 1.0\,\mathrm{mm}$ (using $v_t = 4.03\,\mathrm{m/s}$) and $0.75$ at $d = 0.745\,\mathrm{mm}$ (relative speed $3.09\,\mathrm{m/s}$, fall speed $4.09\,\mathrm{m/s}$ including ${\sim}1\,\mathrm{m/s}$ downward co-flow).
We obtain $\Delta T_{\mathrm{evap}}$ and $\Delta Y_v$ by comparing matched wet and dry rigid-wall 3D CFD runs.
For the polydisperse spray ($d \in [0.3, 1.8]\,\mathrm{mm}$), Eq.~\eqref{eq:em_alpha} gives $\alpha_a / \alpha_a^* = 0.88\text{--}0.90$ at $40\text{--}85\%$ relative humidity.

\section{Effective parameter checks and additional numerical tests}
\label{sec:si_verification}
We use custom OpenFOAM models for the spray and curtain.
We model the spray as three stacked cylinders, where droplets fall with speed $|\mathbf{v}_d| = v_t$ and exert a drag force $\propto (\mathbf{v}_d - \mathbf{u})$ on the air.
In still air, this force adds up to $F_w$ in Eq.~\eqref{eq:em_Fw}.
The droplets exchange heat with the air (temperature $T$) at a rate proportional to $T_w - T$, with the same $h_d A_{\mathrm{drops}}$ as in Eq.~\eqref{eq:em_heatbal}.
The flexible curtain used in 3D CFD--FSI extends Eq.~\eqref{eq:prl_curtain} by adding transverse tension:
\begin{equation}
\partial_z\!\left[\bigl(\rho_s g(z - h_{\mathrm{bot}}) + m_{\mathrm{hem}} g\bigr)\partial_z\delta\right] + \mathcal{T}_y\,\partial_{yy}\delta = \Delta p(y,z),
\label{eq:si_fsi_curtain}
\end{equation}
Here, we apply the hem and rod conditions of Eq.~\eqref{eq:prl_bcs}, free vertical edges ($\partial_y\delta = 0$), and a minimum-gap stop, a stiff penalty, keeping the curtain at least $3.5\,\mathrm{cm}$ from the bather.
We solve Eq.~\eqref{eq:si_fsi_curtain} by the Gauss--Seidel algorithm.
We use a $25\times 51$ grid for the curtain and a transverse tension $\mathcal{T}_y = 0.05\,\mathrm{N/m}$, with zero structural damping.
The coupling between the curtain and the flow uses a $2\,\mathrm{s}$ pressure filter, $2\,\mathrm{s}$ deflection relaxation, and two outer iterations of the PIMPLE pressure--velocity coupling algorithm per time step.
We use adaptive time stepping with Courant numbers limited to $0.8$ and ${\sim}3\text{--}4\,\mathrm{cm}$ hexahedral cells in the shower stall.
We treat all solid surfaces as adiabatic.

\subsection{Range estimates for effective parameters}
\label{sec:si_closures}
The three effective parameters ($\eta_b$, $K_{\mathrm{loop}}$, and $C_d$) cannot be determined directly from measurements.
Their values therefore reflect modeling choices that we based on standard engineering approximations.
To check our chosen values, we invert the 2D model using time-averaged outputs of our rigid-wall 3D CFD runs (End Matter Fig.~\ref{fig:prl_robustness}(f--h)).

To extract $\eta_b^{\mathrm{CFD}}$, we compare matched thermal and isothermal ($T_w = 25^\circ\mathrm{C}$) rigid-wall 3D CFD simulations.
Subtracting the isothermal pressure $\overline{\Delta p}_{\mathrm{iso}}$ removes the vortex contribution, and inverting main-text Eq.~\eqref{eq:prl_buoy} gives
\begin{equation}
\eta_b^{\mathrm{CFD}}
= \frac{-\bigl(\overline{\Delta p} - \overline{\Delta p}_{\mathrm{iso}}\bigr)}{\tfrac{1}{2}\rho_a g H\,(\Delta T_{\mathrm{eff}}^{\mathrm{CFD}} / T_{\mathrm{room}})},
\end{equation}
where $\Delta T_{\mathrm{eff}}^{\mathrm{CFD}}$ is the time-averaged effective shower stall air temperature difference.

To extract $K_{\mathrm{loop}}^{\mathrm{CFD}}$, we use isothermal rigid-wall 3D CFD simulations, where buoyancy vanishes, and invert main-text Eq.~\eqref{eq:prl_vortex}:
\begin{equation}
K_{\mathrm{loop}}^{\mathrm{CFD}}
= \frac{\rho_w Q g H_s}{v_t\,|\overline{\Delta p}_{\mathrm{iso}}|\,L W}.
\end{equation}

To extract $C_d^{\mathrm{CFD}}$, we use rigid-wall 3D CFD simulations with an open far boundary and $|T_w - T_{\mathrm{room}}| \ge 10\,\mathrm{K}$.
For each run, we use the 2D heat balance (Eq.~\eqref{eq:em_heatbal}) to infer the air-exchange rate $Q_{\mathrm{ex}}^{\mathrm{CFD}}$ needed to sustain the simulated temperature difference $\Delta T_{\mathrm{eff}}^{\mathrm{CFD}}$.
We then evaluate Eq.~\eqref{eq:em_qex} at the same temperature difference with $C_d = 1$ and $U_v$ fixed at its 2D model value.
Since $Q_{\mathrm{ex}}$ is proportional to $C_d$ under these conditions, the ratio of the two rates gives
\begin{equation}
C_d^{\mathrm{CFD}}
= \frac{Q_{\mathrm{ex}}^{\mathrm{CFD}}}{Q_{\mathrm{ex}}(C_d = 1)}.
\end{equation}

\subsection{Sensitivity and force-balance checks}
\label{sec:si_forcebal}
Table~\ref{tab:si_checks} lists additional numerical checks for 3D CFD--FSI simulations.
We note that reducing the pressure-filter time from $2$ to $0.5\,\mathrm{s}$ causes mesh inversion.

\begin{table}[ht]
\centering
\caption{\textbf{Additional sensitivity and force-balance checks for 3D CFD--FSI.}}
\label{tab:si_checks}
\small
\setlength{\tabcolsep}{4.5pt}
\renewcommand{\arraystretch}{1.14}
\begin{tabularx}{\textwidth}{@{}l>{\raggedright\arraybackslash}Xccc@{}}
\toprule
Check & Case (observable) & Reference & Comparison & Difference \\
\midrule
Force balance & Hot PEVA ($F_{\mathrm{struct}}$ vs.\ $F_{\mathrm{fluid}}$) & $-0.6592\,\mathrm{N}$ & $-0.6607\,\mathrm{N}$ & $0.21\%$ \\
 & Thin vinyl ($F_{\mathrm{struct}}$ vs.\ $F_{\mathrm{fluid}}$) & $-0.7314\,\mathrm{N}$ & $-0.7316\,\mathrm{N}$ & $0.04\%$ \\
 & Free-hem PEVA ($F_{\mathrm{struct}}$ vs.\ $F_{\mathrm{fluid}}$) & $-0.5308\,\mathrm{N}$ & $-0.5325\,\mathrm{N}$ & $0.33\%$ \\
\midrule[0.25pt]
Spray speed & Droplets, $25^\circ\mathrm{C}$, $v_0 = 6.0\,\mathrm{m/s}$ ($\overline{\Delta p}$) & $-0.163\,\mathrm{Pa}$ & $-0.196\,\mathrm{Pa}$ & $+20\%$ \\
 & Droplets, $40^\circ\mathrm{C}$, $v_0 = 6.0\,\mathrm{m/s}$ ($\overline{\Delta p}$) & $-0.366\,\mathrm{Pa}$ & $-0.377\,\mathrm{Pa}$ & $+2.9\%$ \\
 & Decel.\ continuum, $5.5\text{--}4.0\,\mathrm{m/s}$ ($\delta_{\max}$) & $25.3\,\mathrm{cm}$ & $25.5\,\mathrm{cm}$ & $+0.2\,\mathrm{cm}$ \\
\midrule[0.25pt]
Tension $\mathcal{T}_y$ & Tucked PEVA, $\mathcal{T}_y = 0,\,0.25\,\mathrm{N/m}$ ($\delta_{\max}$) & $25.3\,\mathrm{cm}$ & $25.5,\,24.9\,\mathrm{cm}$ & ${\le}\,0.4\,\mathrm{cm}$ \\
 & Free-hem canvas, $\mathcal{T}_y = 0\,\mathrm{N/m}$ ($\delta_{\max}$) & $15.7\,\mathrm{cm}$ & $15.7\,\mathrm{cm}$ & $0.0\,\mathrm{cm}$ \\
\bottomrule
\end{tabularx}
\end{table}

\section{Single-vortex scaling in two-vortex 3D flow}
\label{sec:si_vortices}
\begin{figure}[ht]
\centering
\includegraphics[width=\textwidth]{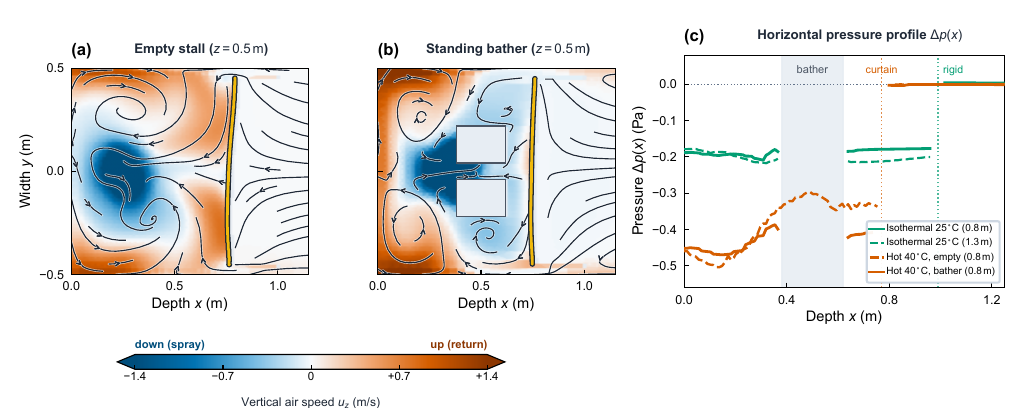}
\caption{\textbf{3D stall circulation and horizontal pressure uniformity.}
\textbf{(a,b)}~Top-down time-averaged vertical air speed $u_z$ and in-plane streamlines $(u_x,u_y)$ at $z=0.50\,\mathrm{m}$ in the empty hot stall and with a standing bather (gold line: flexible curtain).
\textbf{(c)}~Spanwise- and time-averaged horizontal pressure profile $\Delta p(x)$ across the stall for isothermal rigid-wall runs ($25^\circ\mathrm{C}$) and hot flexible-curtain runs ($40^\circ\mathrm{C}$, empty vs.\ standing bather; heights $z$ in parentheses).}
\label{fig:si_vortices}
\end{figure}

In the 3D CFD--FSI simulations, the spray drives two counter-rotating vortices (main-text Fig.~\ref{fig:prl_cfd}(a,b) and Fig.~\ref{fig:si_vortices}(a,b)), while the 2D model assumes a single vortex.
Two points explain why the single-vortex main-text Eq.~\eqref{eq:prl_vortex} works well.

\textit{Splitting the 2D model into two vortices.}
We divide the shower stall into two vortices of width $L_1 + L_2 = L$ sharing the downward droplet force $F_w = \rho_w Q g H_s / v_t$ in fractions $f_1 + f_2 = 1$.
Assuming the same loop-loss coefficient $K_{\mathrm{loop}}$ and vortex areas $\tfrac{1}{2}L_i W$, steady-state momentum balance for each vortex gives:
\begin{equation}
\Delta p_{\mathrm{drive},i} = \frac{2 f_i F_w}{L_i W} = K_{\mathrm{loop}}\,\frac{1}{2}\rho_a U_{v,i}^2 \qquad (i = 1, 2).
\end{equation}
Multiplying by $L_i/L$ and summing over $i=1,2$ yields
\[
\frac{1}{4}\rho_a\sum_{i=1}^2 \frac{L_i}{L}\,U_{v,i}^2 = \frac{F_w}{K_{\mathrm{loop}} L W}.
\]
As such, the mean vortex suction is independent of vortex partitioning of area.

\textit{Uniform horizontal pressure.}
Figure~\ref{fig:si_vortices}(c) shows that the spanwise-averaged pressure varies little from the spray core to the curtain.
In the hot shower stall with a bather, median horizontal speeds at $z=0.50\text{--}1.15\,\mathrm{m}$ are only $0.13\text{--}0.21\,\mathrm{m/s}$ ($\tfrac{1}{2}\rho_a u_h^2 \approx 0.01\text{--}0.03\,\mathrm{Pa}$), so horizontal pressure gradients stay small.

\section{Mechanisms for clinging}
\label{sec:si_coanda}
In the main text, we argue that flow mechanisms do not provide a good explanation for clinging.
Across the simulations in Table~\ref{tab:si_gap}, the net suction stays nearly constant and air speeds remain low as the gap between the bather and the curtain narrows.
As such, with no jet forming, it is more fruitful to consider a thin water film of thickness $h$ that forms between the skin and the curtain.
Such a film would give a capillary pressure of order $\gamma/h$~\cite{deGennes2004}, where $\gamma \approx 0.070\,\mathrm{N/m}$ is the surface tension of water.
For $h = 0.1\text{--}0.5\,\mathrm{mm}$, this gives a pressure of $140\text{--}700\,\mathrm{Pa}$, which is over two orders of magnitude more than the suction pressures in the shower stall (${\sim}0.35\,\mathrm{Pa}$).

\begin{table}[ht]
\centering
\caption{\textbf{Net suction and local gap speeds as the bather--curtain gap narrows under standard shower conditions.} Here $u_{\mathrm{leg}}$ and $u_{\mathrm{torso}}$ are mean 3D speeds $|\overline{\mathbf{u}}|$ inside the bather--curtain gap ($|y| \le 0.20\,\mathrm{m}$, $9\,\mathrm{cm}$ horizontal slabs at $z = 0.50\,\mathrm{m}$ and $1.15\,\mathrm{m}$) averaged over $4$ snapshots.}
\label{tab:si_gap}
\begingroup
\footnotesize
\setlength{\tabcolsep}{4pt}
\begin{tabular}{lcccccc}
\toprule
Curtain & $\rho_s$ ($\mathrm{kg/m^2}$) & $\delta_{\max}$ (cm) & Min.\ gap (cm) & $\overline{\Delta p}$ (Pa) & $u_{\mathrm{leg}}$ (m/s) & $u_{\mathrm{torso}}$ (m/s) \\
\midrule
Rigid wall & --- & $0.0$ & $37.0$ & $-0.337 \pm 0.011$ & $0.29$ & $0.16$ \\
Canvas & $0.35$ & $10.2$ & $26.8$ & $-0.355 \pm 0.007$ & $0.26$ & $0.11$ \\
Cotton & $0.22$ & $14.4$ & $22.6$ & $-0.344 \pm 0.004$ & $0.34$ & $0.10$ \\
PEVA (standard) & $0.10$ & $25.3$ & $11.7$ & $-0.355 \pm 0.006$ & $0.27$ & $0.21$ \\
Thin vinyl (main-text Fig.~\ref{fig:prl_cfd}(e)) & $0.06$ & $33.0$ & $4.0$ ($3.5\,\mathrm{cm}$ stop) & $-0.354 \pm 0.008$ & $0.14$ & $0.22$ \\
\bottomrule
\end{tabular}
\endgroup
\end{table}

\section{SCE experiment}
\label{sec:si_exp}

Experimental geometry, curtain properties, and flow calibration are summarized in \hyperref[app:exp]{Appendix~\ref*{app:exp}}.
The $6.3\,\mathrm{L/min}$ temperature sweep used side Cam.~1 alone, whereas the $4.7\,\mathrm{L/min}$ temperature sweep and the cold flow-rate sweep used both cameras (with front-only continuation for the final flow-rate steps after Cam.~1 stopped).
We synchronized the clocks of Cams.~1 and~2 by audio cross-correlation and jointly calibrated their position, orientation, focal length, and radial distortion against the doorway tape measure and the ink grid of the curtain at rest.
Each data point in main-text Fig.~\ref{fig:prl_hero}(e) is the median hem deflection $\delta_{\mathrm{hem}}$ (Sec.~\ref{sec:si_exp_3d}) over one measurement window.
An additional $12$ open-door control windows recorded in the same sessions are archived in the Zenodo dataset~\cite{Bore2026}; only the $45$ closed-door windows are analyzed here.
The superimposed photos in main-text Fig.~\ref{fig:prl_hero}(d) are from an earlier single-camera experiment in the same stall with poorer accuracy; their hem deflections were read against the foreground tape measure after correcting for parallax~\cite{Bore2026}.

\subsection{3D curtain reconstruction}
\label{sec:si_exp_3d}
\begin{figure}[ht]
\centering
\includegraphics[width=\textwidth]{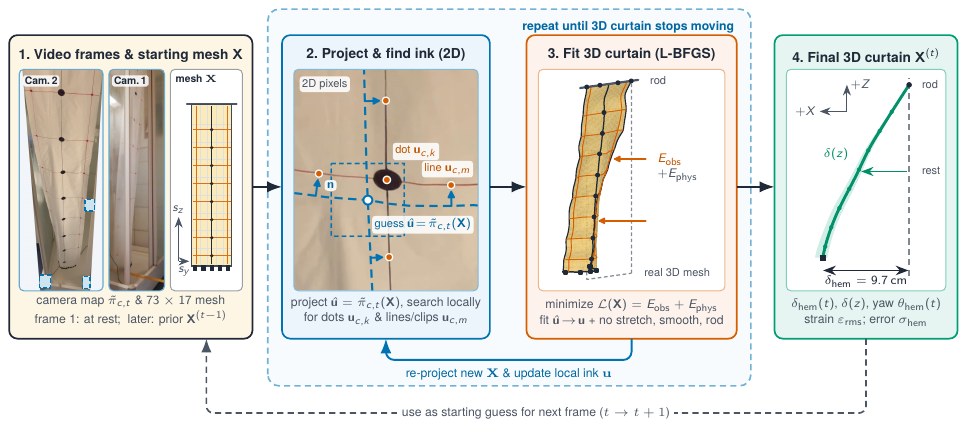}
\caption{\textbf{3D curtain reconstruction algorithm.} Steps~2 and~3 alternate between locating the ink marks and clips in the images and fitting the 3D mesh; the reconstructed curtain is used as input for the next frame.}
\label{fig:si_sft_pipeline}
\end{figure}

To obtain the experimental deflections in main-text Fig.~\ref{fig:prl_hero}(e) and vertical profiles in main-text Fig.~\ref{fig:prl_torque}(d,e), we reconstruct the 3D curtain from videos of the ink grid and bottom clips (\hyperref[app:exp]{Appendix~\ref*{app:exp}}).
We do this by applying the four-step algorithm presented in Fig.~\ref{fig:si_sft_pipeline} (code is provided in~\cite{Bore2026}; parameters in Table~\ref{tab:si_sft_params}).

We define shower stall coordinates as $\mathbf{X} = (X, Y, Z)^\top$, where $+X$ is into the stall, $+Y$ along the curtain width, and $+Z$ upward.
In Step~1, we start from a frame, an initial 3D curtain position guess $\mathbf{X}$, and a corrected camera map $\tilde{\pi}_{c,t}(\mathbf{X})$ that gives the pixel position for a given $\mathbf{X}$.
The camera map is a pinhole model with radial distortion~\cite{Zhang2000}.
For each frame $t$ and camera $c$, it is corrected for phone stabilization, zoom, and tripod drift using the static doorway frame and tiles.
In Step~2, we project $\mathbf{X}$ onto the image and search locally for the marked lines and clips.
In Step~3, we move $\mathbf{X}$ so it lands on these marks.
We do this by minimization using L-BFGS~\cite{Liu1989}, targeting pixel mismatch $E_{\mathrm{obs}}$~\cite{Charbonnier1997}, plus a physical penalty $E_{\mathrm{phys}}$.
This physical penalty keeps the predicted curtain smooth, hanging from the rod, and nearly free of stretch and shear (all terms and weights are given in~\cite{Bore2026}), with similar approaches having been used in~\cite{Brunet2010,Bartoli2015}.
In Step~4, we read out the curtain properties from $\mathbf{X}$, including centerline deflection $\delta(z)$ and the mean hem deflection $\delta_{\mathrm{hem}}$ at the clips.

We fit the 3D curtain to both cameras jointly when both cameras are available, and otherwise use a single camera.
For the sweep filmed only by Cam.~1, the fit also uses the curtain edge seen through the glass door and the curtain curvature from the two-camera fits.
As a check, we marked the clips by hand in 18 frames from 6 measurement windows, and the mean hem position agrees within $0.4\,\mathrm{cm}$ in each window.
Single frames can be considerably more uncertain, especially when the doorway frame hides some of the clips.
For main-text Fig.~\ref{fig:prl_torque}(d--f), we use only Cam.~2, since it gives a smoother centerline than the joint fit.

\begin{table}[t]
\centering
\caption{\textbf{3D curtain reconstruction settings, pressure-inversion parameters, and validation metrics.} The remaining penalty weights are listed with the deposited reconstruction code~\cite{Bore2026}.}
\label{tab:si_sft_params}
\small
\setlength{\tabcolsep}{6pt}
\renewcommand{\arraystretch}{1.15}
\begin{tabularx}{\textwidth}{@{}>{\raggedright\arraybackslash}p{0.19\textwidth}>{\raggedright\arraybackslash}p{0.31\textwidth}>{\raggedright\arraybackslash}X@{}}
\toprule
Term & Symbol \& value & Role / details \\
\midrule
\multicolumn{3}{@{}l}{\textit{3D curtain reconstruction}} \\
Material mesh & $N_z \times N_y = 73\times 17$, $A = 4720\,\mathrm{cm}^2$ & Structured grid aligned to $3$ vertical and $8$ horizontal ink lines ($s_y \in [-13.15, +13.15]\,\mathrm{cm}$, $s_z \in [3.5, 183.0]\,\mathrm{cm}$) \\
\addlinespace[2pt]
Gravity prior ($E_{\mathrm{grav}}$) & $w_g = 0.025$, $\rho_s^{\mathrm{prior}} = 0.0071\,\mathrm{g/cm}^2$, $m_{\mathrm{hem}}^{\mathrm{prior}} = 0.552\,\mathrm{g/cm}$ & Weak gravity term stabilizing hidden regions (not used in pressure inversion) \\
\midrule[0.25pt]
\multicolumn{3}{@{}l}{\textit{Pressure inversion and validation}} \\
Pressure inversion & $N_g = 121$, $\beta = 0.1$, $\sigma_0 = 0.45\,\mathrm{mm}$, $\lambda = 800$ & Uniform grid on $[z_{\mathrm{hem}}, z_{\mathrm{rod}}] = [0.035, 1.835]\,\mathrm{m}$; $9$ centerline heights ($z = 5, 15, \dots, 155\,\mathrm{cm}$); $N_{\mathrm{block}} = 51$ blocks of $5\,\mathrm{s}$ for the near-zero ensemble ($r > 0.96$); smooth main-text Fig.~\ref{fig:prl_torque}(e) curves use $\lambda_{\mathrm{sm}} = 2.0\times 10^{-5}$ (anchor RMS $0.33\,\mathrm{mm}$) \\
\addlinespace[2pt]
Cross-camera validation & $0.28\text{--}0.29\,\mathrm{px}$~line, $0.6\%$~strain, $0.24\text{--}0.35\,\mathrm{cm}$~dot & Front-only fit vs.\ unseen Cam.~1 across temperature and flow-rate sweeps; hem parity in End Matter Fig.~\ref{fig:prl_robustness}(d) ($R^2 = 0.999$ front, $0.979$ side); hidden edges ${\sim}1.3\,\mathrm{cm}$ under yaw at high flow rate \\
\addlinespace[2pt]
Inversion systematics & Rod shift $+0.32\,\mathrm{cm}$; $\pm0.25\,\mathrm{mm}$, $\pm1\,\mathrm{cm}$, $2.5\%$ & Rod-shift correction; uncertainties combined in quadrature for rest position, rod height $z_{\mathrm{rod}}$, camera scale, and curtain and clip mass (total $\sigma_{p,\mathrm{tot}} \le 6\,\mathrm{mPa}$) \\
\bottomrule
\end{tabularx}
\end{table}

\subsection{Pressure-profile inversion}
\label{sec:si_exp_pressure}
Integrating the gravity-tensioned curtain equation (End Matter Eq.~\eqref{eq:em_pressure}) twice with a free hem ($\delta'(z_{\mathrm{hem}}) = 0$) and the curtain pinned at the rod ($\delta(z_{\mathrm{rod}}) = 0$) gives
\begin{equation}
\delta(z)
= -\int_{z}^{z_{\mathrm{rod}}} \frac{1}{\mathcal{T}(\zeta)}
  \left(\int_{z_{\mathrm{hem}}}^{\zeta} \Delta p(\eta)\,\mathrm{d}\eta\right)\mathrm{d}\zeta,
\end{equation}
where $\mathcal{T}(z) = g[m_{\mathrm{hem}} + \rho_s(z - z_{\mathrm{hem}})]$ is the gravity tension.
We measure the time-averaged deflection, $\bar{\mathbf{x}}$, at nine heights (the clips and eight ink-grid crossings).
We map from pressure $\mathbf{p}$ using a finer grid by $\bar{\mathbf{x}} = \mathbf{A}\mathbf{p}$, where the matrix $\mathbf{A}$ does the two integrals.

Flutter moves the curtain as a whole, making the nine deflections vary together.
We account for this by estimating the covariance of $\bar{\mathbf{x}}$, $\hat{\mathbf{C}}_{\mathrm{block}}$, from non-overlapping $5\,\mathrm{s}$ blocks and regularizing it by
\begin{equation}
\mathbf{C}_{\mathrm{stat}} = (1-\beta)\hat{\mathbf{C}}_{\mathrm{block}} + \beta\,\mathrm{diag}(\hat{\mathbf{C}}_{\mathrm{block}}),
\qquad
\mathbf{C}_{\mathrm{tot}} = \mathbf{C}_{\mathrm{stat}} + \sigma_0^2\,\mathbf{I},
\end{equation}
where $\beta$ is the shrinkage weight~\cite{Ledoit2004} and $\sigma_0$ a small noise floor.
We then solve for the pressure by weighted least squares:
\begin{equation}
\hat{\mathbf{p}} = (\mathbf{A}^\top \mathbf{C}_{\mathrm{tot}}^{-1}\mathbf{A} + \lambda\mathbf{R}_1)^{-1}\mathbf{A}^\top \mathbf{C}_{\mathrm{tot}}^{-1}\bar{\mathbf{x}},
\end{equation}
where $\lambda$ is the strength of the smoothness penalty~\cite{Hansen2010}, $\mathbf{R}_1 = \mathbf{D}_1^\top \mathbf{D}_1\,\Delta z$, and $\mathbf{D}_1$ is the derivative operator ($(\mathbf{D}_1\mathbf{p})_i = (p_{i+1}-p_i)/\Delta z$).

\section{Summary of the main 3D CFD--FSI and rigid-wall 3D CFD simulations}
\label{sec:si_audit}
Table~\ref{tab:si_audit} lists the $N=109$ 3D OpenFOAM~\cite{Weller1998} simulations and their averaging windows.

\begingroup
\setlength{\LTcapwidth}{\textwidth}
\renewcommand{\arraystretch}{1.06}
\begin{longtable}{@{}>{\scriptsize}l*{9}{@{\hspace{6.5pt}}>{\scriptsize}r}@{\hspace{6.5pt}}>{\scriptsize}l@{}}
\caption{\textbf{Summary of the {\boldmath$N=109$} 3D CFD--FSI and rigid-wall 3D CFD simulations in the main study} ($\Delta T_{\mathrm{in}}$: stall air temperature difference; $\dot{T}_{\mathrm{in}}$: stall air temperature drift). Flags: \texttt{B} = in $N=40$ tucked benchmark; \texttt{S} = reached $3.5\,\mathrm{cm}$ minimum-gap stop; \texttt{G} = max Gauss--Seidel residual $>10^{-9}\,\mathrm{Pa}$; \texttt{F} = free hem ($h_{\mathrm{bot}}=8\,\mathrm{cm}$, $N=13$ in benchmark); \texttt{T} = flexible run stopped before $80\,\mathrm{s}$ (averaged over listed window).}
\label{tab:si_audit}\\
\toprule
Run ID & $T_w$ & $Q$ & Cells & $t_{\mathrm{end}}$ & Window & $\overline{\Delta p}$ & $\Delta T_{\mathrm{in}}$ & $\dot{T}_{\mathrm{in}}$ & $\delta_{\max}$ & Flags \\
 & ($^\circ$C) & (L/min) & (k) & (s) & (s) & (Pa) & (K) & (K/min) & (cm) & \\
\midrule
\endfirsthead
\toprule
Run ID & $T_w$ & $Q$ & Cells & $t_{\mathrm{end}}$ & Window & $\overline{\Delta p}$ & $\Delta T_{\mathrm{in}}$ & $\dot{T}_{\mathrm{in}}$ & $\delta_{\max}$ & Flags \\
 & ($^\circ$C) & (L/min) & (k) & (s) & (s) & (Pa) & (K) & (K/min) & (cm) & \\
\midrule
\endhead
\bottomrule
\endfoot
\texttt{P2a\_BC01\_hot40\_123k\_SST} & 40 & 9 & 123 & 80.0 & 30--60 & $-0.337$ & $+6.56$ & $+1.2$ & -- & \texttt{--} \\
\texttt{P2a\_BC02\_cold10\_123k\_SST} & 10 & 9 & 123 & 80.0 & 30--60 & $+0.123$ & $-7.87$ & $-3.7$ & -- & \texttt{--} \\
\texttt{P2a\_BC03\_hot40\_Lroom5m\_123k\_SST} & 40 & 9 & 221 & 60.0 & 30--60 & $-0.321$ & $+6.58$ & $+1.8$ & -- & \texttt{--} \\
\texttt{P2a\_C01\_iso25\_pimple\_123k\_SST} & 25 & 9 & 123 & 60.0 & 30--60 & $-0.127$ & -- & -- & -- & \texttt{--} \\
\texttt{P2a\_C02\_iso25\_closedRoom\_123k\_SST} & 25 & 9 & 123 & 60.0 & 30--60 & $-0.126$ & $-0.00$ & $-0.0$ & -- & \texttt{--} \\
\texttt{P2a\_C04\_iso25\_wideGap12\_123k\_SST} & 25 & 9 & 123 & 60.0 & 30--60 & $-0.064$ & $-0.00$ & $-0.0$ & -- & \texttt{--} \\
\texttt{P2a\_C05\_hot40\_wideGap12\_123k\_SST} & 40 & 9 & 123 & 80.0 & 30--60 & $-0.142$ & $+4.81$ & $+1.1$ & -- & \texttt{--} \\
\texttt{P2a\_C06\_iso25\_freeHem08\_123k\_SST} & 25 & 9 & 128 & 90.0 & 30--60 & $-0.170$ & $-0.00$ & $-0.0$ & -- & \texttt{--} \\
\texttt{P2a\_C07\_hot40\_freeHem08\_123k\_SST} & 40 & 9 & 128 & 110.0 & 30--60 & $-0.267$ & $+4.75$ & $+1.7$ & -- & \texttt{--} \\
\texttt{P2a\_C08\_hot40\_maxCo04\_123k\_SST} & 40 & 9 & 123 & 60.0 & 30--60 & $-0.326$ & $+6.52$ & $+1.2$ & -- & \texttt{--} \\
\texttt{P2a\_C09\_hot40\_noPerson\_123k\_SST} & 40 & 9 & 118 & 60.0 & 30--60 & $-0.355$ & $+7.37$ & $+2.5$ & -- & \texttt{--} \\
\texttt{P2a\_F01\_hot40\_326k\_SST} & 40 & 9 & 326 & 60.0 & 30--60 & $-0.357$ & $+6.65$ & $+2.3$ & -- & \texttt{--} \\
\texttt{P2a\_F02\_cold05\_326k\_SST} & 5 & 9 & 326 & 100.0 & 70--100 & $+0.218$ & $-10.86$ & $+0.3$ & -- & \texttt{--} \\
\texttt{P2a\_F03\_cold10\_326k\_SST} & 10 & 9 & 326 & 100.0 & 70--100 & $+0.152$ & $-8.77$ & $-0.0$ & -- & \texttt{--} \\
\texttt{P2a\_F04\_cold13\_326k\_SST} & 13 & 9 & 326 & 100.0 & 70--100 & $+0.081$ & $-7.34$ & $+0.0$ & -- & \texttt{--} \\
\texttt{P2a\_F05\_cold15\_326k\_SST} & 15 & 9 & 326 & 150.0 & 120--150 & $+0.050$ & $-6.38$ & $+0.2$ & -- & \texttt{--} \\
\texttt{P2a\_GFSI01\_hot40\_PEVA\_123k\_SST} & 40 & 9 & 123 & 120.0 & 50--80 & $-0.355$ & $+6.28$ & $-0.2$ & $+25.3$ & \texttt{B} \\
\texttt{P2a\_GFSI02\_hot40\_thinVinyl\_123k\_SST} & 40 & 9 & 123 & 100.0 & 50--80 & $-0.354$ & $+5.80$ & $+1.1$ & $+33.0$ & \texttt{B,S,G} \\
\texttt{P2a\_GFSI03\_cold10\_PEVA\_123k\_SST} & 10 & 9 & 123 & 100.0 & 50--80 & $+0.150$ & $-8.33$ & $-0.8$ & $-9.9$ & \texttt{B} \\
\texttt{P2a\_L00\_MP\_iso25\_evapOFF} & 25 & 9 & 81 & 60.0 & 30--60 & $-0.163$ & $-0.02$ & $+0.0$ & -- & \texttt{--} \\
\texttt{P2a\_L01\_MP\_hot40\_RH40\_evapON} & 40 & 9 & 81 & 60.0 & 30--60 & $-0.366$ & $+4.88$ & $+2.1$ & -- & \texttt{--} \\
\texttt{P2a\_L02\_MP\_hot40\_RH40\_evapOFF} & 40 & 9 & 81 & 60.0 & 30--60 & $-0.362$ & $+6.80$ & $+2.2$ & -- & \texttt{--} \\
\texttt{P2a\_L03\_MP\_hot40\_RH85\_evapON} & 40 & 9 & 81 & 60.0 & 30--60 & $-0.356$ & $+5.28$ & $+1.6$ & -- & \texttt{--} \\
\texttt{P2a\_L04\_MP\_cold10\_RH40\_evapON} & 10 & 9 & 81 & 60.0 & 30--60 & $+0.081$ & $-7.55$ & $-2.3$ & -- & \texttt{--} \\
\texttt{P2a\_L05\_MP\_hot40\_mono0745\_evapON} & 40 & 9 & 81 & 60.0 & 30--60 & $-0.402$ & $+5.21$ & $+1.7$ & -- & \texttt{--} \\
\texttt{P2a\_M01\_iso25\_123k\_SST} & 25 & 9 & 123 & 80.0 & 30--60 & $-0.127$ & $-0.00$ & $-0.0$ & -- & \texttt{--} \\
\texttt{P2a\_M02\_iso25\_215k\_SST} & 25 & 9 & 216 & 60.0 & 30--60 & $-0.147$ & $-0.00$ & $-0.0$ & -- & \texttt{--} \\
\texttt{P2a\_M03\_iso25\_326k\_SST} & 25 & 9 & 326 & 60.0 & 30--60 & $-0.162$ & $-0.00$ & $-0.0$ & -- & \texttt{--} \\
\texttt{P2a\_M04\_iso25\_326k\_WALE\_bwd} & 25 & 9 & 326 & 60.0 & 30--60 & $-0.151$ & -- & -- & -- & \texttt{--} \\
\texttt{P2a\_S01\_slotExcl\_iso25\_123k\_SST} & 25 & 9 & 123 & 60.0 & 30--60 & $-0.120$ & $-0.00$ & $-0.0$ & -- & \texttt{--} \\
\texttt{P2a\_S02\_slotExcl\_iso25\_326k\_SST} & 25 & 9 & 326 & 60.0 & 30--60 & $-0.141$ & $-0.00$ & $-0.0$ & -- & \texttt{--} \\
\texttt{P2b\_FL326\_cold10\_PEVA} & 10 & 9 & 326 & 80.0 & 50--80 & $+0.148$ & $-8.93$ & $-1.5$ & $-8.8$ & \texttt{B} \\
\texttt{P2b\_FL326\_hot40\_PEVA} & 40 & 9 & 326 & 80.0 & 50--80 & $-0.351$ & $+6.56$ & $+0.3$ & $+25.3$ & \texttt{B} \\
\texttt{P2b\_FQ05\_hot40\_PEVA} & 40 & 5 & 123 & 80.0 & 50--80 & $-0.263$ & $+5.24$ & $+1.3$ & $+18.9$ & \texttt{B} \\
\texttt{P2b\_FQ15\_hot40\_PEVA} & 40 & 15 & 123 & 80.0 & 50--80 & $-0.436$ & $+6.65$ & $+0.4$ & $+29.3$ & \texttt{B,S} \\
\texttt{P2b\_FQ15\_iso25\_PEVA} & 25 & 15 & 123 & 80.0 & 50--80 & $-0.145$ & $+0.00$ & $+0.0$ & $+12.0$ & \texttt{B} \\
\texttt{P2b\_FQ20\_hot40\_PEVA} & 40 & 20 & 123 & 80.0 & 50--80 & $-0.473$ & $+7.02$ & $+0.8$ & $+33.0$ & \texttt{B,S} \\
\texttt{P2b\_L06\_MP\_hot48\_RH40\_evapON} & 48 & 9 & 81 & 60.0 & 30--60 & $-0.469$ & $+7.01$ & $+1.7$ & -- & \texttt{--} \\
\texttt{P2b\_L07\_MP\_hot40\_Q15\_evapON} & 40 & 15 & 81 & 60.0 & 30--60 & $-0.463$ & $+5.87$ & $+2.0$ & -- & \texttt{--} \\
\texttt{P2b\_L08\_MP\_iso25\_Q15\_evapOFF} & 25 & 15 & 81 & 60.0 & 30--60 & $-0.229$ & $-0.02$ & $+0.0$ & -- & \texttt{--} \\
\texttt{P2b\_M02\_cotton022} & 40 & 9 & 123 & 80.0 & 50--80 & $-0.344$ & $+6.63$ & $+0.7$ & $+14.4$ & \texttt{B} \\
\texttt{P2b\_M03\_canvas035} & 40 & 9 & 123 & 80.0 & 50--80 & $-0.355$ & $+6.78$ & $+0.6$ & $+10.2$ & \texttt{B} \\
\texttt{P2b\_M04\_hem015} & 40 & 9 & 123 & 80.0 & 50--80 & $-0.357$ & $+6.72$ & $+0.5$ & $+8.7$ & \texttt{B} \\
\texttt{P2b\_M05\_hem030} & 40 & 9 & 123 & 80.0 & 50--80 & $-0.346$ & $+6.91$ & $+0.7$ & $+5.0$ & \texttt{B} \\
\texttt{P2b\_M06\_freeHem08\_PEVA} & 40 & 9 & 128 & 100.0 & 50--80 & $-0.284$ & $+4.41$ & $+0.3$ & $+33.5$ & \texttt{F,S,G} \\
\texttt{P2b\_M07\_freeHem08\_thinVinyl} & 40 & 9 & 128 & 85.0 & 50--80 & $-0.294$ & $+4.65$ & $+1.6$ & $+33.5$ & \texttt{F,S,G} \\
\texttt{P2b\_M08\_wideGap12\_PEVA} & 40 & 9 & 123 & 80.0 & 50--80 & $-0.155$ & $+4.47$ & $-0.5$ & $+13.1$ & \texttt{B,G} \\
\texttt{P2b\_M10\_dclear025\_PEVA} & 40 & 9 & 126 & 80.0 & 50--80 & $-0.390$ & $+5.59$ & $+0.1$ & $+21.5$ & \texttt{B,S} \\
\texttt{P2b\_M11\_noPerson\_PEVA} & 40 & 9 & 118 & 110.0 & 50--80 & $-0.279$ & $+7.39$ & $+1.0$ & $+20.7$ & \texttt{B} \\
\texttt{P2b\_M12\_wideGap08\_PEVA} & 40 & 9 & 123 & 80.0 & 50--80 & $-0.204$ & $+4.89$ & $+0.8$ & $+16.0$ & \texttt{B} \\
\texttt{P2b\_M13\_dclear050\_PEVA} & 40 & 9 & 126 & 80.0 & 50--80 & $-0.309$ & $+7.43$ & $+0.2$ & $+24.3$ & \texttt{B} \\
\texttt{P2b\_P01\_T10\_Q5\_r06} & 10 & 5 & 123 & 80.0 & 50--80 & $+0.150$ & $-6.94$ & $-0.8$ & $-13.1$ & \texttt{B} \\
\texttt{P2b\_P02\_T10\_Q15\_r10} & 10 & 15 & 123 & 80.0 & 50--80 & $+0.120$ & $-9.47$ & $-0.6$ & $-7.2$ & \texttt{B} \\
\texttt{P2b\_P03\_T15\_Q9\_r06} & 15 & 9 & 123 & 80.0 & 50--80 & $+0.057$ & $-5.79$ & $-0.5$ & $-4.3$ & \texttt{B} \\
\texttt{P2b\_P04\_T25\_Q5\_r06} & 25 & 5 & 123 & 80.0 & 50--80 & $-0.078$ & $-0.00$ & $-0.0$ & $+8.3$ & \texttt{B} \\
\texttt{P2b\_P05\_T25\_Q20\_r10} & 25 & 20 & 123 & 80.0 & 50--80 & $-0.191$ & $+0.00$ & $+0.0$ & $+15.4$ & \texttt{B} \\
\texttt{P2b\_P06\_T25\_Q15\_r22} & 25 & 15 & 123 & 80.0 & 50--80 & $-0.174$ & $+0.00$ & $+0.0$ & $+7.7$ & \texttt{B} \\
\texttt{P2b\_P07\_T35\_Q5\_r10} & 35 & 5 & 123 & 80.0 & 50--80 & $-0.210$ & $+3.92$ & $+0.6$ & $+14.9$ & \texttt{B} \\
\texttt{P2b\_P08\_T35\_Q15\_r06} & 35 & 15 & 123 & 80.0 & 50--80 & $-0.350$ & $+4.51$ & $+0.7$ & $+32.9$ & \texttt{B,S,G} \\
\texttt{P2b\_P09\_T35\_Q9\_r22} & 35 & 9 & 123 & 80.0 & 50--80 & $-0.271$ & $+4.88$ & $+1.2$ & $+11.4$ & \texttt{B} \\
\texttt{P2b\_P10\_T45\_Q5\_r06} & 45 & 5 & 123 & 80.0 & 50--80 & $-0.312$ & $+6.30$ & $+0.4$ & $+29.2$ & \texttt{B} \\
\texttt{P2b\_P11\_T45\_Q15\_r22} & 45 & 15 & 123 & 80.0 & 50--80 & $-0.525$ & $+9.40$ & $-0.2$ & $+21.5$ & \texttt{B} \\
\texttt{P2b\_P12\_T45\_Q9\_r35} & 45 & 9 & 123 & 80.0 & 50--80 & $-0.432$ & $+8.57$ & $+0.7$ & $+12.4$ & \texttt{B} \\
\texttt{P2b\_R326\_hot40\_WALE\_bwd} & 40 & 9 & 326 & 60.0 & 30--60 & $-0.386$ & $+7.00$ & $+1.7$ & -- & \texttt{--} \\
\texttt{P2b\_RC05\_123k} & 5 & 9 & 123 & 60.0 & 30--60 & $+0.222$ & $-10.55$ & $-3.5$ & -- & \texttt{--} \\
\texttt{P2b\_RC13\_123k} & 13 & 9 & 123 & 60.0 & 30--60 & $+0.066$ & $-6.25$ & $-2.9$ & -- & \texttt{--} \\
\texttt{P2b\_RC15\_123k} & 15 & 9 & 123 & 60.0 & 30--60 & $+0.026$ & $-5.03$ & $-2.0$ & -- & \texttt{--} \\
\texttt{P2b\_RQ05\_hot40\_123k} & 40 & 5 & 123 & 60.0 & 30--60 & $-0.239$ & $+5.01$ & $+2.6$ & -- & \texttt{--} \\
\texttt{P2b\_RQ05\_iso25\_123k} & 25 & 5 & 123 & 60.0 & 30--60 & $-0.083$ & $-0.00$ & $-0.0$ & -- & \texttt{--} \\
\texttt{P2b\_RQ15\_hot40\_123k} & 40 & 15 & 123 & 60.0 & 30--60 & $-0.399$ & $+7.82$ & $+1.2$ & -- & \texttt{--} \\
\texttt{P2b\_RQ15\_iso25\_123k} & 25 & 15 & 123 & 60.0 & 30--60 & $-0.177$ & $+0.00$ & $+0.0$ & -- & \texttt{--} \\
\texttt{P2b\_RQ20\_hot40\_123k} & 40 & 20 & 123 & 60.0 & 30--60 & $-0.445$ & $+8.16$ & $+1.1$ & -- & \texttt{--} \\
\texttt{P2b\_RQ20\_iso25\_123k} & 25 & 20 & 123 & 60.0 & 30--60 & $-0.202$ & $-0.00$ & $-0.0$ & -- & \texttt{--} \\
\texttt{P2b\_T00\_cold05\_thinVinyl} & 5 & 9 & 123 & 80.0 & 50--80 & $+0.237$ & $-10.84$ & $-0.4$ & $-22.2$ & \texttt{B} \\
\texttt{P2b\_T01\_cold05\_PEVA} & 5 & 9 & 123 & 80.0 & 50--80 & $+0.238$ & $-11.01$ & $-1.2$ & $-16.4$ & \texttt{B} \\
\texttt{P2b\_T03\_cold13\_PEVA} & 13 & 9 & 123 & 80.0 & 50--80 & $+0.087$ & $-6.94$ & $-1.1$ & $-5.5$ & \texttt{B} \\
\texttt{P2b\_T04\_cold15\_PEVA} & 15 & 9 & 123 & 80.0 & 50--80 & $+0.036$ & $-5.50$ & $-0.7$ & $-1.9$ & \texttt{B} \\
\texttt{P2b\_T05\_cool20\_PEVA} & 20 & 9 & 123 & 80.0 & 50--80 & $-0.052$ & $-2.86$ & $-0.3$ & $+4.5$ & \texttt{B} \\
\texttt{P2b\_T06\_iso25\_PEVA} & 25 & 9 & 123 & 80.0 & 50--80 & $-0.110$ & $-0.00$ & $+0.0$ & $+9.0$ & \texttt{B} \\
\texttt{P2b\_T07\_warm32\_PEVA} & 32 & 9 & 123 & 80.0 & 50--80 & $-0.217$ & $+3.24$ & $+0.5$ & $+15.9$ & \texttt{B} \\
\texttt{P2b\_T08\_hot48\_PEVA} & 48 & 9 & 123 & 80.0 & 50--80 & $-0.453$ & $+8.50$ & $+0.4$ & $+31.6$ & \texttt{B,S} \\
\texttt{P2c\_C10\_hot40\_nNonOrtho1\_123k\_SST} & 40 & 9 & 123 & 60.0 & 30--60 & $-0.305$ & $+6.35$ & $+1.7$ & -- & \texttt{--} \\
\texttt{P2c\_F06\_hot48\_326k\_SST} & 48 & 9 & 326 & 60.0 & 30--60 & $-0.464$ & $+9.65$ & $+2.1$ & -- & \texttt{--} \\
\texttt{P2c\_F07\_hot40\_Q15\_326k\_SST} & 40 & 15 & 326 & 60.0 & 30--60 & $-0.454$ & $+7.84$ & $+1.2$ & -- & \texttt{--} \\
\texttt{P2c\_F08\_iso25\_Q15\_326k\_SST} & 25 & 15 & 326 & 60.0 & 30--60 & $-0.203$ & $+0.00$ & $+0.0$ & -- & \texttt{--} \\
\texttt{P2e\_FH\_cold10\_PEVA} & 10 & 9 & 128 & 80.0 & 50--80 & $-0.001$ & $-6.79$ & $-0.5$ & $-8.0$ & \texttt{F,G} \\
\texttt{P2e\_FH\_cold10\_rigid} & 10 & 9 & 128 & 80.0 & 30--60 & $-0.005$ & $-6.56$ & $-2.1$ & -- & \texttt{--} \\
\texttt{P2e\_FH\_cold15\_PEVA} & 15 & 9 & 128 & 80.0 & 50--80 & $-0.069$ & $-4.51$ & $-1.0$ & $+8.7$ & \texttt{F,G} \\
\texttt{P2e\_FH\_hot40\_canvas035} & 40 & 9 & 128 & 80.0 & 50--80 & $-0.237$ & $+4.63$ & $+0.8$ & $+15.7$ & \texttt{F} \\
\texttt{P2e\_L09\_MP\_hot40\_RH85\_evapOFF} & 40 & 9 & 81 & 60.0 & 30--60 & $-0.368$ & $+6.72$ & $+2.1$ & -- & \texttt{--} \\
\texttt{P2e\_L10\_MP\_hot40\_mono\_evapOFF} & 40 & 9 & 81 & 60.0 & 30--60 & $-0.379$ & $+6.92$ & $+1.6$ & -- & \texttt{--} \\
\texttt{P2e\_WG08\_cold10\_PEVA} & 10 & 9 & 123 & 80.0 & 50--80 & $+0.081$ & $-7.38$ & $-0.8$ & $-4.3$ & \texttt{B} \\
\texttt{P2e\_WG12\_cold10\_PEVA} & 10 & 9 & 123 & 80.0 & 50--80 & $+0.070$ & $-6.98$ & $-0.4$ & $-3.5$ & \texttt{B,G} \\
\texttt{P2f\_F09\_hot40\_832k\_SST} & 40 & 9 & 832 & 60.0 & 30--60 & $-0.341$ & $+6.76$ & $+2.2$ & -- & \texttt{--} \\
\texttt{P2f\_L11\_MP\_hot40\_v6\_evapON} & 40 & 9 & 81 & 60.0 & 30--60 & $-0.377$ & $+4.71$ & $+2.2$ & -- & \texttt{--} \\
\texttt{P2f\_L12\_MP\_iso25\_v6\_evapOFF} & 25 & 9 & 81 & 60.0 & 30--60 & $-0.196$ & $-0.03$ & $+0.0$ & -- & \texttt{--} \\
\texttt{P2f\_M05\_iso25\_832k\_SST} & 25 & 9 & 832 & 60.0 & 30--60 & $-0.119$ & $-0.00$ & $-0.0$ & -- & \texttt{--} \\
\texttt{P2f\_Ty000\_FH\_hot40\_canvas035} & 40 & 9 & 128 & 80.0 & 50--80 & $-0.239$ & $+4.63$ & $+1.2$ & $+15.7$ & \texttt{--} \\
\texttt{P2f\_Ty000\_hot40\_PEVA} & 40 & 9 & 123 & 80.0 & 50--80 & $-0.366$ & $+6.11$ & $+0.6$ & $+25.5$ & \texttt{--} \\
\texttt{P2f\_Ty025\_hot40\_PEVA} & 40 & 9 & 123 & 80.0 & 50--80 & $-0.353$ & $+6.19$ & $+0.1$ & $+24.9$ & \texttt{G} \\
\texttt{P2f\_decel\_hot40\_PEVA} & 40 & 9 & 123 & 80.0 & 50--80 & $-0.361$ & $+6.07$ & $+0.4$ & $+25.5$ & \texttt{--} \\
\texttt{P2h\_FH\_cold05\_PEVA} & 5 & 9 & 128 & 80.0 & 50--80 & $+0.042$ & $-8.68$ & $+0.1$ & $-16.3$ & \texttt{F,G} \\
\texttt{P2h\_FH\_cold05\_Q5\_PEVA} & 5 & 5 & 128 & 80.0 & 50--80 & $+0.067$ & $-6.47$ & $-0.4$ & $-17.1$ & \texttt{F,G} \\
\texttt{P2h\_FH\_cold075\_Q15\_PEVA} & 7.5 & 15 & 128 & 75.3 & 40--70 & $-0.003$ & $-8.95$ & $-0.6$ & $-8.9$ & \texttt{F,T,G} \\
\texttt{P2h\_FH\_cold115\_PEVA} & 11.5 & 9 & 128 & 80.0 & 50--80 & $-0.028$ & $-6.36$ & $-0.8$ & $-2.8$ & \texttt{F,G} \\
\texttt{P2h\_FH\_cold125\_PEVA} & 12.5 & 9 & 128 & 80.0 & 50--80 & $-0.026$ & $-5.88$ & $-0.8$ & $-1.5$ & \texttt{F,G} \\
\texttt{P2h\_FH\_cool20\_PEVA} & 20 & 9 & 128 & 80.0 & 50--80 & $-0.128$ & $-2.00$ & $-0.3$ & $+19.2$ & \texttt{F,G} \\
\texttt{P2h\_FH\_iso25\_PEVA} & 25 & 9 & 128 & 78.8 & 40--70 & $-0.179$ & $-0.00$ & $-0.0$ & $+28.8$ & \texttt{F,T,G} \\
\texttt{P2h\_FH\_warm29\_PEVA} & 29 & 9 & 128 & 63.4 & 30--63 & $-0.173$ & $+1.18$ & $+0.4$ & $+31.4$ & \texttt{F,S,T,G} \\
\end{longtable}
\endgroup

\end{document}